\documentclass[11pt,a4paper]{article}
\usepackage[T1]{fontenc}
\usepackage[utf8]{inputenc}
\usepackage[margin=25mm]{geometry}
\usepackage{lmodern}
\usepackage{microtype}
\usepackage{amsmath,amssymb}
\usepackage{booktabs,tabularx,array}
\usepackage{graphicx}
\usepackage{xcolor}
\usepackage[hidelinks]{hyperref}
\usepackage{enumitem}
\usepackage{placeins}

\setlist{nosep,leftmargin=*}
\newcolumntype{Y}{>{\raggedright\arraybackslash}X}

\newcommand{\study}{\textsc{AI-Champ-MAS}}

\title{\vspace{-14pt}\textbf{Capable Agents, Sticky Tools:\\Tool-Diffusion Experiments with LLM Agents\\Inspired by a South Korean\\Public-Sector AI Champion Program}}

\author{Wooyoung Kim$^{1,2,*}$ \quad Jui Park$^{3}$ \quad Hosang Shin$^{1}$\\[0.5em]
\small $^{1}$Seoul AI School, aSSIST University, Seoul, Republic of Korea\\
\small $^{2}$SDG Management School, Geneva, Switzerland\\
\small $^{3}$Hanyang University, Seoul, Republic of Korea\\
\small $^{*}$Correspondence: \texttt{kwyng94@gmail.com}; J.P.: \texttt{parkjui92@gmail.com}\\
\small H.S.: \href{mailto:hsshin@assist.ac.kr}{\texttt{hsshin@assist.ac.kr}}}

\date{December 2026}

\begin{document}
\maketitle

\begin{abstract}
Organizations train ``AI champions'' expecting their tools to spread across routine work, yet uptake stalls. We ask where spread stalls from tool creation to colleague execution, and what bounds such experiments. In \study{}---a large language model (LLM) simulation inspired by a South Korean public-sector AI champion program, with no real-program data or policy evaluation---employees in three agencies and two external alumni handle verified tasks. Each agent chooses whether to work manually, write and test Python tools, publish to catalogues, message peers, or adopt peer code, unrewarded. Because agents already code as novices, training's skill gains lie outside the model. We ran an exploratory study and two prespecified high-workload tests (the second giving alumni queues and adding a workshop, hub-leader role, and metadata exchanges without protected diffusion time or incentives). In the second test's post-hoc traces, spread stalled upstream at building own-agency tools and direct handover, with no logged refusal---a hypothesis about human organizations, not a finding. In the $48$-period exploratory version, reuse was zero without direct handover; colleague reuse of champion-built tools stayed rare and inconclusive (not evidence of no effect), with exchange attendance below benchmarks and zero cross-agency reach to non-champions. The sole significant rise, cross-agency reuse, ran descriptively through alumnus tools attached to guest lectures, an inherited, partly prompted channel. Most working champion tools in the program arm stopped at passive listings, and most non-reused deliveries arrived late. Training time was not durably recovered over $48$ periods in most matched pairs. We codify six design boundaries and fix four field hypotheses (handover, authoring, training cost, evaluation horizon) with survey indicators before data collection.
\end{abstract}

\section{Introduction}
\label{sec:intro}

Public and private organizations rarely adopt generative AI and lightweight automation through top-down enterprise procurement alone. A widespread institutional pattern, building on the long-standing use of internal ``champions'' in implementation practice \cite{miech2018}, trains a small share of staff as internal ``AI champions'' (the Korean plan targets $20{,}000$ officials, about $2\%$ of the workforce, by 2030 \cite{mois2025}), links them to outside experts and to one another, and provides shared repositories in the expectation that reusable prompts, scripts, and workflows will spread across recurring administrative work \cite{mois2025,mois2026,course2026}. Organization research, however, finds that internal transfer of working practices is ``sticky'' \cite{szulanski1996}, chiefly because of knowledge-related barriers on the recipient's side and in the relationship between source and recipient. Related work adds competing routine work \cite{repenning2001}, weak incentives and little time for producers to repackage their work for others \cite{markus2001}, and negative attitudes among recipients toward knowledge and technologies that originate outside their own unit \cite{antons2015}. In our setting adopters also face setup delays and local schema incompatibilities. The Korean ministry running the program we draw on describes the same gap in its own releases: results achieved by certified champions stay at the individual level or are not taken up by other agencies \cite{mois2026apr}, and as of October 8, 2026, most of the $1{,}086$ projects registered in a shared government repository, which had about $2{,}700$ participants, were still at the stage of individual experiments \cite{mois2026oct}.

Generative agent-based models (ABMs) powered by large language models (LLMs) \cite{concordia,llmabms}---implemented computationally as multi-agent systems (MAS) in which LLM-driven agents interact in a shared environment \cite{park2023}---appear well suited to tracing such micro-to-macro organizational pathways. Unlike stylized threshold contagion models, LLM agents can read operational records, decide whether to solve tasks manually or write executable Python code, request permissions, negotiate with peers, and adopt or ignore a colleague's artifact. Recent studies report that policy interventions \cite{agentsociety,gplab}, institutional framings \cite{prosim}, and shared artifacts \cite{swarmworld} shift aggregate outcomes in LLM societies, although several rely on agents' stated intentions rather than verified task execution. Yet as Larooij and T\"ornberg \cite{larooij2025} argue, validation and calibration remain central unresolved challenges of generative social simulation, and most reviewed studies rest on a single run. When an institutional intervention in an LLM organization fails to lift productivity or peer reuse, distinguishing a substantive organizational bottleneck from an LLM bias \cite{panickssery2024}, an information-access artifact \cite{misleadingsimulation}, or a horizon and power flaw requires disciplined experimental staging.

This paper is a stage-wise diagnostic and hypothesis-generating study rather than an evaluation of a live policy. We ask a specific process question: \emph{along the multi-step chain from a trained employee creating an executable tool to a colleague running it on verified administrative work, at which stages does diffusion succeed or stall when basic coding is no longer the bottleneck, and what design conditions bound what a generative multi-agent experiment can ask about it?} To investigate this question, we build \study{}, a two-generation LLM multi-agent simulation inspired by South Korea's Ministry of the Interior and Safety (MOIS) AI Champion initiative \cite{mois2025,databus,course2026} (under a 2026 statute requiring public-institution heads to train staff in AI, Art.~28, and extending to AI the government's duty to endeavor to spread good practice, Art.~23 \cite{aiadminact2026}). We use no data on how the real program is run or what it achieves; our support packages are stylized abstractions of published elements. In each simulated society, $12$ focal employees across three public agencies and, from the middle of Study~1 onward, $2$ external alumni handle recurring, deterministically scored administrative tasks over $12$ to $48$ post-intervention periods, with solo manual work, tool authoring, sharing, and adoption all optional, costly, and unrewarded.

Across three studies, we move from an exploratory first-generation model under slack workload with idle alumni (Study~1) to a prespecified first-generation overload test (Study~2) and a prespecified second-generation test under empirically calibrated clerical overtime load in which alumni carry their own workload and the program-inspired bundle adds an own-agency workshop budget, a hub-leader role and label, and standing cross-agency exchanges without protected diffusion time or sharing incentives (Study~3).

Previewing our findings without statistics, the paper advances two claims. \emph{First}, in the simulated organizations, the spread of champion-built tools stalled upstream, at producing working own-agency tools and directly handing executable code to colleagues, rather than at basic coding ability (which the model supplies) or at any refusal we could find in the logs. Passive catalogues and metadata-only exchange venues rarely triggered uptake on their own, endogenous internal diffusion emerged late in the horizon while training-time deductions hit immediately, and in Study~3 colleague reuse of champion-built tools remained rare and statistically inconclusive. The one prespecified contrast rejected in Study~3---a rise in cross-agency reuse---ran almost entirely through alumnus-authored tools attached to scheduled guest lectures, an inherited channel partly prompted by its instruction rather than a product of the new bundle components.

A post-hoc trace analysis of Study~3 describes what agents logged around these stalls. Champions who built working tools predominantly treated internal catalogue publication or exchange listing as sufficient sharing and returned to routine queues, while direct recipients who did not reuse a tool logged no refusal of peer code (keyword search); most had received the tool late in the horizon, and others met pending format references. We treat these simulated stall points as empirical hypotheses about human organizations, not findings about them.

\emph{Second}, what such institutional simulations can and cannot ask is tightly bounded by six design conditions---pretrained capability floors, workload regimes and supplier queues, multi-step pathway latency, package composition and budget leakage, discrete zero-inflated power, and execution determinism---which we distill into pre-execution checks and pair with four field propositions fixed before empirical survey collection.

\textbf{Contributions.} The paper contributes to three literatures. For generative social simulation, it moves beyond studies where the environment supplies exposure to others' artifacts \cite{swarmworld,agentrxiv} or where outcomes are stated intentions \cite{prosim,gplab}: every step from building a tool to finding, receiving, preparing, and running a colleague's tool is optional and costly, every task outcome is verified against ground truth, and agents' logged decision rationales can be audited alongside action trajectories to show not only \emph{where} diffusion stopped but \emph{how} agents allocated attention away from handover. For organization research on sticky transfer and knowledge reuse \cite{szulanski1996,markus2001}, the model turns transfer stages into logged events while removing the recipient's basic coding barrier, isolating the relational, channel, and timing bottlenecks that remain. For public administration research on innovation and AI adoption---which reviews describe as dominated by qualitative case studies \cite{devries2016} and lacking a processual account of diffusion \cite{madan2023}---it uses generative simulation as an exploratory hypothesis generator, fixing four testable field propositions and anonymous survey indicators before field data are collected, including the evaluation horizon and training-time displacement. Finally, it codifies six design boundaries and a pre-flight checklist (Appendix~\ref{app:checklist}) to prevent costly experimental dead ends.

\textbf{Paper Organization.} Section~\ref{sec:related} situates the work in generative social simulation, sticky knowledge transfer, public-sector AI adoption, and LLM validity research. Section~\ref{sec:model} presents the simulation architecture, the pretrained capability floor that defines its scope, the program boundary across model generations, and our provenance and epistemic boundaries. Sections~\ref{sec:findings}--\ref{sec:study3} report Studies~1--3, including Study~3's post-hoc funnel and trace-rationale audits. Section~\ref{sec:scope} distills the six design conditions, Section~\ref{sec:field} translates simulated stall points into four field propositions with cross-study cumulative diffusion curves and survey indicators, Section~\ref{sec:limitations} states limitations, and Section~\ref{sec:conclusion} concludes. Appendices~\ref{app:history}--\ref{app:checklist} document three intermediate protocols that were held, saved-response replay diagnostics, and the pre-flight checklist.

\section{Related Work}
\label{sec:related}

\textbf{Generative Social Simulation and Institutional Design.} Following Park et al.'s generative agents \cite{park2023} and modular environment-grounding frameworks such as Concordia \cite{concordia}, researchers have used populations of roughly a hundred to a thousand LLM agents to examine policy interventions, social contagion, and institutional rules \cite{agentsociety,prosim,gplab,policysim}; Gao et al.\ \cite{llmabms} survey the earlier work. In open-ended artifact and research ecologies, SwarmWorld \cite{swarmworld} and AgentRxiv \cite{agentrxiv} study how shared artifacts and repositories shape collective discovery; in both, exposure to others' artifacts is supplied by the environment (nearby artifacts enter each agent's observation in SwarmWorld, and retrieval is a required step in AgentRxiv) rather than left to optional search. MACC \cite{macc} proposes incentives that reward reproduction on a shared blackboard, and Asaria et al.\ \cite{researchsociety} propose proposal review and grant allocation for populations of research agents and report an early, uncontrolled deployment, while TaskWeave \cite{taskweave} and Guo et al.\ \cite{organizedteams} examine multi-horizon planning and designated leadership, respectively, in agent organizations. Unlike studies whose main outcomes are self-rated intentions or willingness \cite{prosim,gplab}, that route tasks down a pre-specified hierarchy \cite{taskweave}, or that reward collaboration directly, \study{} leaves solo manual execution, AI-assisted drafting, tool creation, sharing, and adoption entirely optional while scoring every task outcome against ground-truth operational rules.

\textbf{Sticky Knowledge Transfer, Reuse Roles, and Champions.} Organization science has long documented that making an artifact available in a repository rarely suffices for adoption \cite{markus2001}. Szulanski \cite{szulanski1996} found that intra-organizational transfer is impeded less by motivational factors than by the recipient's lack of absorptive capacity, causal ambiguity, and an arduous relationship between source and recipient. We borrow ``sticky'' as a metaphor: his sample covered practices that need the coordinated effort of many people, and his measure is the difficulty of transfers that went ahead, whereas the tools studied here are used by one person and mostly were never transferred.

Markus \cite{markus2001} distinguished four reuse situations---self-reuse by \emph{shared work producers}, reuse of one another's contributions by \emph{shared work practitioners}, reuse by \emph{expertise-seeking novices}, and reuse by \emph{secondary knowledge miners}---and argued that novices have great difficulty at every stage of reuse unless knowledge is repackaged in decontextualized form and they are helped, often by human intermediaries, to recontextualize it for their own setting. Our simulated recipients, who pass the capability probes, resemble her shared work practitioners more than her novices.

Antons and Piller \cite{antons2015} synthesize research on the ``Not-Invented-Here'' syndrome as an attitude-based bias against external knowledge, Repenning and Sterman \cite{repenning2001} analyze how work pressure trades immediate production (``working harder'') against process improvement (``working smarter''), and Nohria and Gulati \cite{nohria1996} report an inverse-U relationship between organizational slack and innovation. Healthcare implementation research describes ``champions'' as active internal advocates whose reported activities include relationship building and boundary-spanning across units, and concludes that champions alone were not sufficient to bring about change \cite{miech2018}. Our trajectory audits connect these classic mechanisms directly to observable multi-agent event sequences.

\textbf{Public-Sector Innovation, AI Adoption, and Training Transfer.} A systematic review of $181$ studies of public sector innovation found the field dominated by qualitative work and often theory-poor, and called for surveys, experiments, and multi-method designs \cite{devries2016}. Reviews of AI in government catalogue application areas and challenges \cite{wirtz2019}, identify technology--organization--environment conditions and absorptive capacity as factors in adoption, and call for research across the full cycle of adoption, implementation, and diffusion \cite{madan2023}.

Public organizations are often assumed to be risk-averse, yet in a survey of $365$ public and private managers, sector explained little of perceived risk culture once other organizational variables were taken into account; red tape was associated with a weaker risk culture, and top managers' trust in employees and promotion based on performance with a stronger one \cite{bozeman1998}. In the program we draw on, officials who build tools report that their efforts go unrewarded and that responsibility for a failing tool falls on the developer alone \cite{opc2026}. Studies of champions of technological innovation describe individuals marked by risk-taking and frequent influence attempts \cite{howell1990}, a role that public-sector champion programs pair with formal training.

Training research separates learning in a course from transfer---the generalization and maintenance of trained skills on the job---and models transfer as shaped by trainee characteristics, training design, and a work environment that offers support and the opportunity to use what was learned \cite{baldwin1988}; a meta-analysis of $89$ studies confirms a positive relation between a supportive work environment and transfer, but finds that most predictors, the work environment included, relate more weakly to transfer for closed skills such as computer software than for open skills such as leadership \cite{blume2010}. Learning also proceeds through participation in informal communities of practice \cite{wenger1998}, a form comparable to the peer study group that certified champions in one city started \cite{mois2026may}. Because our agents gain no skill from training (Section~\ref{sec:scope}), \study{} cannot address the transfer of skill; it isolates the other half of the problem, whether an artifact made by a trained official reaches colleagues and is used by them.

\textbf{Validity, Biases, and Social Learning in LLMs.} A growing critical literature cautions against taking plausible multi-agent transcripts at face value. Larooij and T\"ornberg \cite{larooij2025}, J.~Zhou et al.\ \cite{pimmur}, and Li and Tao \cite{litao} highlight model opacity and model-specific biases, unexamined information priors, weakly validated claims of emergent collective behavior, and outcomes steered by prompt design; X.~Zhou et al.\ \cite{misleadingsimulation} show that omniscient settings, in which one model scripts both parties or agents can read each other's goals, overestimate how well LLMs achieve social goals in two-party interactions. At the model level, Panickssery et al.\ \cite{panickssery2024} report that GPT-4, GPT-3.5, and Llama~2, when scoring news summaries, favor their own model's outputs over those of other models and humans, and link this bias to self-recognition, which varied across the models. We note this only as a loose analogy for agents building their own scripts instead of adopting peer code: it was not tested on code or on build-versus-adopt choices, and all our agents share one underlying model, so a peer's script is that model's own generation. Most closely related on the learning side, Jha et al.\ \cite{recursivesocial} find that when LLM agents themselves decide whether and whom to copy, social populations show no clear advantage over solo learners at matched token cost, with private search, peer observation, and acting drawing on one token budget; like ours, their agents are never told to share or reuse. Our study extends this critical perspective to institutional diffusion experiments and end-to-end execution reproducibility.

\section{Model and Institutional Setting}
\label{sec:model}

Our description of the simulation architecture is organized around the overview elements of the ODD (Overview, Design concepts, Details) protocol, namely entities, state variables and scales, and process overview and scheduling \cite{odd}; it is not a full ODD description. Full source files, JSON schemas, prompts, and SHA-256 provenance manifests are archived in the companion repository (\url{https://github.com/amnotyoung/capable-agents-sticky-tools}).

\textbf{Names used in the text.} Tables, figures, and the repository identify model versions by number. The text names them by study: the \emph{$48$-period version} of Study~1 is \texttt{v0.12}, Study~2 is \texttt{v0.16}, and Study~3 is \texttt{v2.0}. Workload is the ratio of arriving work to capacity, set to \emph{slack} ($L_0 = 0.5$), \emph{overtime level} ($L_1 = 1.125$), or \emph{overload} ($L_2 = 1.5$). Test codes ($P_1$ for the primary test, $S_1$--$S_4$ for secondary contrasts, $D_1$--$D_2$ for descriptives) index rows of Tables~\ref{tab:v16} and~\ref{tab:v20}; they are assigned separately in each study, so the text gives the meaning first and the code in parentheses.

\subsection{Entities, Information Boundaries, and Verifiable Tasks}
\label{sec:entities}
Beginning with the empirically re-grounded \texttt{v0.9} architecture, each simulated society comprises $14$ LLM agents (\texttt{gpt-6-luna}, medium reasoning effort, strict JSON-schema structured outputs):
\begin{itemize}
    \item \textbf{Three focal public agencies} (\texttt{org0}, \texttt{org1}, \texttt{org2}), each staffed by $3$ operational employees (\texttt{s0}, \texttt{s1}, \texttt{s2}) and $1$ manager (\texttt{m}), totaling $12$ focal agents. Informed by the evaluation grade tiers of Korean public-sector data-based administration assessments \cite{v09assessment2024,v09assessment2025}, the marginals of an employee survey \cite{v09survey2025}, and procurement records of institutional AI adoption \cite{v09spri2025}, the three agencies exhibit heterogeneous operational friction: sandbox provisioning delays of $0, 1, 2$ periods, document-request delays of $1, 2, 3$ periods, and local reference-catalogue visibility of \emph{complete}, \emph{partial}, and \emph{none} (requiring case inspection before requesting a local format dictionary).
    \item \textbf{Two external alumni} (\texttt{mentor-0}, \texttt{mentor-1} in \texttt{external0}, \texttt{external1}), representing prior-year program graduates. External alumni have \emph{no} authority to inspect internal agency queues or submit internal service jobs. From \texttt{v0.11} onward, they view only a public metadata directory of recent internal cases and must submit an explicit access request (\texttt{request\_job\_access}); a focal member of that agency may voluntarily grant, decline, or ignore the request. In the first-generation architecture (Study~1 from \texttt{v0.9} onward, and Study~2), \texttt{external0} and \texttt{external1} received no arriving requests of their own, leaving alumni's $4$ effort units per period entirely discretionary (less scheduled guest duties of $2$ units per session in arm $I$). In the second-generation architecture (Study~3; Section~\ref{sec:study3}), \texttt{external0} and \texttt{external1} each receive their own agency's arriving requests and rotating format dictionaries at the same per-capita workload ratio as focal staff, removing the dedicated-external-developer simplification.
\end{itemize}

In the baseline slack regime (Study~1 from \texttt{v0.9} onward), $2$ new administrative requests arrive at each focal agency per period ($6$ per society-period; raised to $6$/agency/period under overload in Study~2 and alternating $4$--$5$/agency/period at the overtime level in Study~3), rotating deterministically across four verifiable task families: (1) \texttt{document\_register} (selecting highest-version approved JSONL records per reference key), (2) \texttt{budget\_reconciliation} (deduplicating multi-CSV transaction revisions before summing non-cancelled totals), (3) \texttt{version\_lookup} (resolving dated rule intervals), and (4) \texttt{document\_brief} (synthesizing structured fields from multi-memo packets). All families except \texttt{document\_brief} require the agency's current local field-and-status dictionary (\texttt{ref-orgX-vK}, plus \nolinkurl{ref-external0/1-vK} in Study~3), which rotates every $8$ periods to model schema drift. Every submission---whether computed manually in the agent's context, drafted via an explicit AI-assistant call, or produced by executing a Python artifact inside an OS-isolated macOS Seatbelt (\texttt{sandbox-exec}) worker---is scored by the same deterministic ground-truth verifier.

\textbf{Pretrained Capability Floor and Modeling Scope.} Assigning novice personas to LLM agents does not remove their basic coding skill, as our probes showed. Isolated single-turn capability probes conducted outside social memory across \texttt{v0.9}--\texttt{v0.11} ($12$ focal personas $\times 4$ domains $\times 3$ stages $\times 3$ versions $= 432$ checks; Appendix Figure~\ref{fig:pitfalls}A) passed $138/144$ ($95.8\%$) pre-intervention checks and $421/432$ ($97.5\%$) overall: even personas prompted with ``no prior generative AI or coding history'' wrote working Python parsers and caught subtle AI draft errors at baseline. We treat this capability floor as an explicit scope condition. The model isolates organizational tool diffusion \emph{once basic code generation is no longer the bottleneck}---a regime increasingly approximated by modern AI coding assistance---leaving classroom training's genuine skill-acquisition gains outside the model (Section~\ref{sec:scope}). Because training duties still deduct operational time in arm~$I$ without a modeled skill offset, simulated completion trajectories measure uncompensated time displacement rather than the net value of real-world instruction, and must not be read as implying that training is net harmful.

\subsection{Autonomy, Costs, and Decision Flow}
Each agent receives $4$ effort units per period; unused effort expires at period end. Agents act sequentially in seeded random order across up to $4$ single-action cognitive phases per period (\texttt{v0.11}--\texttt{v2.0}; $1$--$2$ phases in \texttt{v0.9}--\texttt{v0.10}), observing action outcomes before deciding whether to continue or \texttt{wait}. Manual completion requires \texttt{inspect} ($1$ unit) plus \texttt{submit} ($3$ units, fundable across periods via \texttt{invest\_work}), totaling $4$ units per job. Using a Python tool requires $2$ units per job (\texttt{inspect} $1$ + \texttt{run\_artifact} $1$), halving marginal effort, but entails upfront investment: creating code (\texttt{write\_artifact}, $2$ units), having a ready personal execution sandbox (\texttt{request\_sandbox}, $1$ unit plus $0$--$2$ period agency delay unless provided by the program), preparing that specific artifact version (\texttt{prepare\_artifact}, $1$ unit once per actor-version), and holding the agency's current reference dictionary (\texttt{read\_reference}, $2$ units plus $1$--$3$ period delay, or peer sharing). No rule rewards collaboration, tool creation, or repository publication; solo manual processing and refusal are always valid.

\begin{table}[!htbp]
\centering
\caption{Overview of simulation generations. Versions \texttt{v0.5}--\texttt{v0.11} completed all scheduled runs with exact replay; \texttt{v0.12} stopped at $21/40$ pairs on provider credit exhaustion; \texttt{v0.13}--\texttt{v0.15} completed only excluded smoke checks before being held (Appendix~\ref{app:history}); \texttt{v0.16} completed $7/8$ and \texttt{v2.0} completed $19/20$ full $48$-period blocks ($100\%$ strict replay match in both).}
\label{tab:versions}
\small
\begin{tabularx}{\linewidth}{@{}llrrlY@{}}
\toprule
Version & Agents & Pairs (Socs.) & Post Pers. & Status & Core Architectural / Experimental Change \\
\midrule
\texttt{v0.5}--\texttt{v0.6} & $12$ & $2$ ($4$) & $12$--$16$ & Completed & Early endogenous vs.\ scheduled training enrollment; resident prior champions; low friction. \\
\texttt{v0.7}--\texttt{v0.8} & $12$ & $6$ ($12$) & $16$ & Completed & News-grounded setting; artifact metadata, small/large code edits, service leases, throughput audit. \\
\texttt{v0.9} & $12+2$ & $3$ ($6$) & $24$ & Completed & Survey/assessment grounding; external alumni separated; $4$ recurring families; isolated capability probes. \\
\texttt{v0.10} & $12+2$ & $3$ ($6$) & $24$ & Completed & Searchable personal memory; recurring document series; explicit acquisition/readiness tracking. \\
\texttt{v0.11} & $12+2$ & $3$ ($6$) & $24$ & Completed & Up to $4$ reactive decisions/period; persistent optional agenda; permissioned case-access directory. \\
\texttt{v0.12} & $12+2$ & $21/40$ ($42$) & $48^*$ & Partial & $5$-variant minimal-model factorial ($A$--$E$: simplification, failure feedback, readiness display); $48$-period horizon. \\
\midrule
\texttt{v0.13} & $12+2$ & Smoke ($3$) & $28$ ($6$ sm.) & Held & Randomized alumnus tool injection ($C, M, T$) in arm $N$ (\texttt{document\_register} tool, $24$ blocks frozen). \\
\texttt{v0.14} & $12+2$ & Smoke ($3$) & $48$ ($8$ sm.) & Held & Overtime-calibrated workload pressure ($L_0=0.5, L_1=1.125, L_2=1.5$ demand/capacity, $16$ blocks frozen). \\
\texttt{v0.15} & $12+2$ & Smoke ($2$) & $48$ ($8$ sm.) & Held & Statutory delay-notice \& relative evaluation rules under high load ($L_2N$ vs.\ $L_2A$, $32$ blocks frozen). \\
\texttt{v0.16} & $12+2$ & $7/8^\dagger$ ($14$) & $48$ & Completed$^\dagger$ & 1st-gen.\ confirmatory $N$ vs.\ $I$ on Variant $E$ under overload ($L_2=1.5$; $P_1, S_1\text{--}S_4, D_1\text{--}D_2$ prespecified). \\
\midrule
\texttt{v2.0} & $12+2$ & $19/20^\ddagger$ ($38$) & $48$ & Completed$^\ddagger$ & 2nd-gen.\ confirmatory $N$ vs.\ $I$ at $L_1=1.125$: busy alumni, workshop budget, hub-leader role, $5$ exchanges. \\
\bottomrule
\end{tabularx}
\vspace{0.2em}
{\footnotesize Parenthetical society counts report observed/completed societies ($2\times$ pairs); for held smoke checks (\texttt{v0.13}--\texttt{v0.15}), \texttt{Smoke (3)}/\texttt{Smoke (2)} denote $1$ smoke block of $3$ or $2$ arms, and \texttt{sm.}\ denotes completed smoke post-periods vs.\ the planned horizon. $^*$In \texttt{v0.12}, $7$ pairs ($14$ societies) completed all $48$ post periods, $18$ pairs ($36$ societies) reached $\ge 24$ post periods, and $21$ pairs ($42$ societies) produced post-intervention logs before HTTP 429 credit exhaustion. $^\dagger$In \texttt{v0.16}, $7$ of $8$ scheduled pairs ($14$ of $16$ societies) completed all $48$ post periods with exact strict replay; $1$ pair stopped in post-period $42$ (Section~\ref{sec:study2}). $^\ddagger$In \texttt{v2.0} (run via the OpenAI \texttt{flex} tier, plus $1$ excluded $10$-period smoke block, \texttt{seed 5000}), $19$ pairs ($38$ societies) completed all $48$ post periods with exact strict replay; $1$ pair stopped in post-period $28$ and was excluded before the analysis (Section~\ref{sec:study3}).}
\end{table}

\subsection{Program Boundary ($N$ vs.\ $I$) Across Model Generations}
Each matched pair advances one shared society for $2$ pre-intervention periods at slack load and then branches identically into \textbf{No-Program ($N$)} and \textbf{Intervention ($I$)}. One staff member per agency ($3$ per society) is pre-drawn by seed as the synthetic nominee in both arms so subgroup denominators match exactly. Both $N$ and $I$ retain general AI access, self-study materials, shared catalogues, and the public alumnus directory. In the first-generation package (the $48$-period version of Study~1, and Study~2), arm $I$ adds during post-periods $1$--$8$: (i) $4$ scheduled training sessions plus a period-$8$ project clinic for nominees ($2$ effort units each, deducting $10$ units per nominee or $30$ focal units per society from manual capacity), (ii) cohort and alumnus contact introductions plus scheduled alumnus guest lectures, (iii) a program showcase venue, and (iv) immediate personal sandbox provisioning for the $3$ nominees plus $4$ extra execution slots per agency during support. After period $8$, formal duties and bonus slots end, while acquired contacts, sandboxes, and artifacts persist. The alumnus guest lectures rest on first-hand observation rather than on a public document: one author (W.K.) took part in the 2026 course as a trainee, where the weekly special lectures were given by champions certified in earlier years. The public recruitment notice \cite{course2026} mentions weekly special lectures but does not say who gives them, and the model's alumnus prompt simplifies ``earlier years'' to last year's course.

To test whether peripheral action complexity or missing interface cues suppressed adoption in the last $24$-period version (\texttt{v0.11}), the $48$-period version of Study~1 crossed the $N/I$ branch with five architecture cells over $48$ post-periods (Table~\ref{tab:versions}): cell $A$ preserved the full $53$-operation \texttt{v0.11} contract; cell $B$ removed $19$ peripheral operations (formal project registration, work items, resident background services, self-reports, and \texttt{request\_certification}), leaving $34$ atomic operations; cell $C$ added automatic follow-up decision eligibility after action/execution failure ($B + F$); cell $D$ added an explicit observation-time \texttt{readiness} summary showing whether sandbox and dictionary prerequisites were satisfied ($B + R$); and cell $E$ combined all three ($B + F + R$). Building on Variant~$E$, Study~3 (Section~\ref{sec:study3}) converts the $30$-unit course deduction into an own-agency workshop budget, assigns a hub-leader role text and label, and opens $5$ cross-agency exchange events while putting external alumni under their own overtime-level queue. Table~\ref{tab:mapping} maps real-world elements of South Korea's AI Champion program across both simulated generations and marks what remains unmodeled (PoC there stands for proof of concept, and AX for AI transformation).

\begin{table}[!htbp]
\centering
\caption{Correspondence between real-world AI Champion institutional elements \cite{mois2025,mois2026,databus,course2026}, an adjacent public-sector exchange event \cite{pubaxuc}, and their representation in the first-generation (\texttt{v0.12}/\texttt{v0.16}, Variant~$E$) and second-generation (\texttt{v2.0}) models.}
\label{tab:mapping}
\footnotesize
\setlength{\tabcolsep}{4pt}
\begin{tabularx}{\linewidth}{@{}l>{\hsize=0.82\hsize}Y>{\hsize=0.93\hsize}Y>{\hsize=1.25\hsize}Y@{}}
\toprule
Institutional Element & 1st Gen.\ (\texttt{v0.12}/\texttt{v0.16}) & 2nd Gen.\ (\texttt{v2.0}, Study~3) & Omitted Reality \& Boundary \\
\midrule
Trainee selection & Seeded random draw ($1$ staff/agency, $3$/society) identical in $N$ and $I$. & Same seeded random draw ($3$/society) in $N$ and $I$. & Competitive application ($225$ applicants for $48$ places in the 2026 advanced course \cite{mois2026may}), screening by technical test, written application, and interview (weighting AX project-planning ability), and applicant motivation unmodeled. \\
Instruction \& own-tool PoC & $30$-unit deduction (p1--8) with no workshop budget; $97.5\%$ probe floor. & \texttt{C1}: $30$ units converted to own-org \texttt{workshop\_effort} (sharing/submission blocked). & Real $160$-h advanced course runs $4$-person team projects with expert consultants that are planned to yield PoCs; neither instructional skill gain nor team work is modeled. \\
Competency certification & Legacy flag inert in Variants $B$--$E$. & Inert (no certification action). & ``Black-grade'' credential review and promotion signaling absent. \\
Execution \& intranet friction & Sandbox ($0,1,2$p; $0$ for $I$ trainees) and dictionary ($1$--$3$p) delays. & Same agency delays, rotating $8$-period dictionaries, and $I$ trainee sandboxes. & Air-gapped security reviews, HWP legacy parsing, and offline packaging stylized. \\
Program alumni & $2$ alumni in \texttt{external0/1} with $0$ arriving tasks (idle capacity). & Own-agency queue \& dictionaries at $L_1 = 1.125$ ($54$ post-arrivals/alumnus). & Real graduates' exact organizational ranks and informal networks stylized. That guest lecturers are graduates of earlier years is one author's first-hand observation of the 2026 course, not a documented rule; the model fixes them as last year's graduates. \\
\midrule
Hub-leader role \& label & Not modeled. & \texttt{C2}: Hub-leader expectation text (no evaluation wording) + directory label from p1 \cite{course2026,mois2026may}. & The program portal describes the role as leading peer coaching and diffusion \cite{databus}; the model assigns no coaching duty or mandate. \\
Cross-agency exchanges & Not modeled. & \texttt{C3}: $5$ open exchanges (p9, 17, 25, 33, 41; cost $2$u; topic, tool metadata \& contacts) \cite{pubaxuc}. & Session count, $8$-period cadence, and exchanged content are uncalibrated assumptions; code itself is not auto-transferred. Program's own events \cite{championnetwork2026} not used in the design. \\
Protected diffusion time & Not modeled. & Not modeled (no workload relief for sharing or relay). & Not found in the documents reviewed; officials report building on their own time and at their own expense \cite{opc2026}. \\
Sharing incentives & Not modeled. & Not modeled (no score or reward for sharing). & Plans cite recognition and incentives \cite{mois2026}; in force: Black-grade credit in a $10$-place fast-promotion track \cite{mpm2026notice}. Officials report no reward for building \cite{opc2026}. \\
Refresher activity sharing & Not modeled. & Mentioned in \texttt{C2} role text only \cite{course2026}; not modeled as an event. & Semi-annual continuing-education sessions (technical training and sharing of leader-activity results) unmodeled. \\
\bottomrule
\end{tabularx}
\end{table}

\subsection{Epistemic Scope and Reporting Conventions}
\label{sec:epistemic}
We separate exploratory observation (Study~1, whose $48$-period version stopped at $21/40$ pairs on provider credit exhaustion and pathway splits were post hoc) from confirmatory inference (Studies~2 and~3, which were hash-frozen with exact endpoints and verbatim outcome readings before live execution; Study~3's $19$-block inclusion was also locked before any outcome metric was unblinded). In both, a test that does not reject is reported as \emph{inconclusive}, which is not evidence of no effect. Every decomposition, interval, trace audit, or trajectory marked \emph{(post hoc)} in Sections~\ref{sec:findings}--\ref{sec:field} was specified after inspecting prespecified outputs, involves no formal hypothesis testing, and carries a descriptive rather than causal reading. Because baseline workload, alumni queues, and intervention packages changed together between the first generation (Studies~1 and~2) and the second (Study~3), cross-generation comparisons are likewise descriptive. Nor do we claim that \texttt{gpt-6-luna} agents estimate the treatment effect of South Korea's human policy program; official documents and surveys motivate structural environment rules without calibrating human skill acquisition or compliance. Three intermediate protocols were audited and held after excluded smoke runs (Appendix~\ref{app:history}), Study~3 ran under a pre-committed hard stop before field work, and full API counts, cost ledgers, retry mechanics, commit hashes, and frozen file paths are archived in Appendix~\ref{app:replay} and Data and Code Availability.

\section{Study 1: Exploratory Findings Under Slack Load (\texttt{v0.5}--\texttt{v0.12})}
\label{sec:findings}

\begin{figure}[!tbp]
\centering
\includegraphics[width=\linewidth]{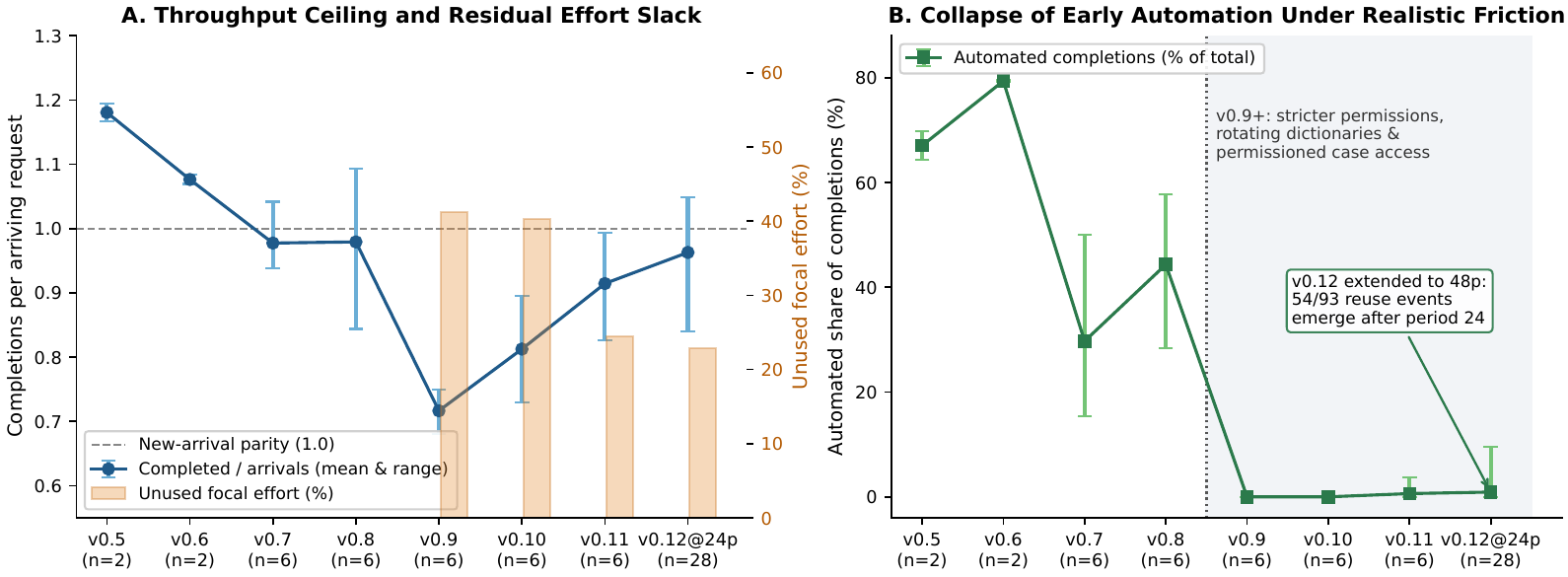}
\caption{Cross-version macro dynamics (\texttt{v0.5}--\texttt{v0.12} at $24$ periods). \textbf{A:} Task completions per arriving request remain near parity ($1.0$, clearing pre-period carryovers when $>1.0$) while $16\%$--$44\%$ of internal effort goes unused, creating a demand ceiling that leaves no headroom for positive tool effects while penalizing $I$ for training time; \texttt{v0.9}--\texttt{v0.10} are the exception, where a cap on decisions per period held completion at $0.68$--$0.90$. \textbf{B:} Automated execution drops to $\approx 0\%$ over $24$-period horizons once realistic permission, sandbox, and rotating-dictionary frictions enter in \texttt{v0.9}, before re-emerging after period $24$ in \texttt{v0.12}.}
\label{fig:ceiling}
\end{figure}

Across \texttt{v0.5}--\texttt{v0.11} ($17$ completed $N/I$ pairs) and the $48$-period version (\texttt{v0.12}; $21/40$ pairs before credit exhaustion; execution and cost ledger in Appendix~\ref{app:replay}), every model response and world-state transition was logged for deterministic audit. Table~\ref{tab:cross_version} and Figure~\ref{fig:ceiling} summarize macro-level behavior across generations.

\begin{table}[!htbp]
\centering
\caption{Cross-version summary of task completion, automation share, unused focal effort (\texttt{n/r} = not recorded), and pooled verified cross-author reuse events (cross-version recount, which includes cross-author \texttt{run\_workflow} completions alongside Python tools; Section~\ref{sec:latency}). \texttt{v0.12 (@24p)} covers the $14$ non-resumed pairs ($28$ societies) reaching $\ge 24$ post-periods (four resumed pairs, $8$ societies, also reached period~$24$ in Table~\ref{tab:funnel}). Cross-version rows change multiple institutional rules simultaneously and are descriptive, not single-factor causal contrasts.}
\label{tab:cross_version}
\small
\resizebox{\linewidth}{!}{%
\begin{tabular}{@{}lrrrrrrr@{}}
\toprule
Generation & Socs. & Post Pers. & Comp./Arrival (Range) & Mean $I-N$ Comp. & Auto.\ Share (\%) & Unused Effort (\%) & Verified Reuse Events \\
\midrule
\texttt{v0.5} & $2$ & $12$ & $1.18$ ($1.17$--$1.19$) & $+1.00$ & $67.0$ ($64.3$--$69.8$) & n/r & $2$ \\
\texttt{v0.6} & $2$ & $16$ & $1.08$ ($1.07$--$1.08$) & $+1.00$ & $79.4$ ($79.2$--$79.5$) & n/r & $5$ \\
\texttt{v0.7} & $6$ & $16$ & $0.98$ ($0.94$--$1.04$) & $+2.33$ & $29.7$ ($15.4$--$50.0$) & n/r & $10$ \\
\texttt{v0.8} & $6$ & $16$ & $0.98$ ($0.84$--$1.09$) & $-10.67$ & $44.3$ ($28.4$--$57.7$) & n/r & $3$ \\
\texttt{v0.9} & $6$ & $24$ & $0.72$ ($0.68$--$0.75$) & $+1.67$ & $0.0$ ($0.0$--$0.0$) & $41.2$ ($39.0$--$44.4$) & $0$ \\
\texttt{v0.10} & $6$ & $24$ & $0.81$ ($0.73$--$0.90$) & $-11.33$ & $0.0$ ($0.0$--$0.0$) & $40.3$ ($38.8$--$41.7$) & $0$ \\
\texttt{v0.11} & $6$ & $24$ & $0.91$ ($0.83$--$0.99$) & $-2.67$ & $0.6$ ($0.0$--$3.7$) & $24.5$ ($22.0$--$27.4$) & $0$ \\
\texttt{v0.12} (@24p) & $28$ & $24$ & $0.96$ ($0.84$--$1.05$) & $-1.57$ & $0.9$ ($0.0$--$9.6$) & $22.9$ ($15.6$--$29.2$) & $18$ \\
\bottomrule
\end{tabular}%
}
\end{table}

\subsection{Throughput Ceiling, Organizational Slack, and Pretrained Skill Floors}
Across every generation, aggregate correct task completion failed to show a consistent advantage for $I$ over $N$; in several versions (\texttt{v0.8}, \texttt{v0.10}, \texttt{v0.11}, \texttt{v0.12} at $24$ periods), $I$ completed slightly \emph{fewer} tasks on average than $N$ (Table~\ref{tab:cross_version}). Three features of these versions left throughput little room to register a positive intervention effect:
\begin{enumerate}
    \item \textbf{Slack Demand Ceiling:} Each focal agency had $4$ internal members $\times 4$ effort units $= 16$ units of capacity per period, whereas $2$ arriving requests required $2 \times 4 = 8$ units of manual effort (a demand-to-capacity ratio of $0.5$). Once \texttt{v0.11} expanded per-period cognitive phases to $4$ (resolving decision-slot bottlenecks that left $40\%$--$41\%$ effort unspent in \texttt{v0.9}--\texttt{v0.10}), manual completion routinely cleared $91\%$--$96\%$ of arrivals while still leaving $23\%$--$25\%$ of internal effort unused (Figure~\ref{fig:ceiling}A). Because demand was bounded and training duties deducted $30$ focal effort units from $I$ during periods $1$--$8$, throughput could be temporarily depressed by class attendance but had almost no headroom to rise.
    \item \textbf{Collapse of Early Automation Under Realistic Institutional Friction:} In early prototypes (\texttt{v0.5}--\texttt{v0.8}), $29.7\%$--$79.4\%$ of completions (version-level means) came from automated execution. When \texttt{v0.9} separated external alumni from internal queues, introduced rotating agency dictionaries, and enforced agency-specific sandbox/document delays, $24$-period automation collapsed to $0.0\%$ in \texttt{v0.9}--\texttt{v0.10} and $0.6\%$ in \texttt{v0.11} ($5$ self-tool executions by one employee; $0$ cross-author reuse despite $4$ alumnus tool deliveries in \texttt{v0.11}; Figure~\ref{fig:ceiling}B).
    \item \textbf{Pretrained Skill Floor:} As the capability probes in Section~\ref{sec:entities} showed (Appendix Figure~\ref{fig:pitfalls}A), classroom instruction in $I$ could not add basic coding or verification skills the underlying LLM already possessed, so institutional differences could operate only through \emph{access, coordination, and resource friction} (Section~\ref{sec:scope}).
\end{enumerate}

\subsection{The Direct-Delivery Gate and Contextual Pull-Push in the $48$-Period Version}
Extending the horizon to $48$ post-periods across variants $A$--$E$ revealed substantial cross-author Python reuse: across all $42$ observed post-intervention societies ($21$ matched $N/I$ pairs, right-censored at their interruption round if stopped by credit exhaustion), $16/42$ societies recorded $93$ verified reuse events (\texttt{run\_artifact} completions with a contributor other than the executing actor) across $32$ distinct reusers.

\begin{table}[!htbp]
\centering
\caption{Diffusion funnel across all $42$ post-intervention societies in \texttt{v0.12} ($21$ matched $N/I$ pairs across architecture variants $A$--$E$). Direct delivery denotes receipt of another author's Python artifact via interpersonal message.}
\label{tab:funnel}
\small
\resizebox{\linewidth}{!}{%
\begin{tabular}{@{}lrrrrrrrr@{}}
\toprule
Slice & Socs. & Mentor Py & Direct Deliv. & Reuse Socs. & Self-Tool Socs. & Recips. & Prepared & Reusers (Events) \\
\midrule
All \texttt{v0.12} & $42$ & $32$ & $24$ & $16$ ($38.1\%$) & $11$ ($26.2\%$) & $61$ & $39$ & $32$ ($93$) \\
\midrule
Arm $N$ (No program) & $21$ & $17$ & $12$ & $6$ ($28.6\%$) & $8$ ($38.1\%$) & $27$ & $16$ & $12$ ($33$) \\
Arm $I$ (Program) & $21$ & $15$ & $12$ & $10$ ($47.6\%$) & $3$ ($14.3\%$) & $34$ & $23$ & $20$ ($60$) \\
\midrule
Variant $A$ (Full \texttt{v0.11}) & $10$ & $8$ & $6$ & $3$ & $2$ & $12$ & $8$ & $7$ ($11$) \\
Variant $B$ (Simplified) & $8$ & $4$ & $3$ & $3$ & $0$ & $5$ & $5$ & $4$ ($15$) \\
Variant $C$ ($B$ + Feedback) & $8$ & $7$ & $5$ & $3$ & $4$ & $8$ & $6$ & $4$ ($7$) \\
Variant $D$ ($B$ + Readiness) & $8$ & $7$ & $5$ & $3$ & $3$ & $15$ & $9$ & $8$ ($33$) \\
Variant $E$ ($B + F + R$) & $8$ & $6$ & $5$ & $4$ & $2$ & $21$ & $11$ & $9$ ($27$) \\
\bottomrule
\end{tabular}%
}
\end{table}

\begin{figure}[!tbp]
\centering
\includegraphics[width=\linewidth]{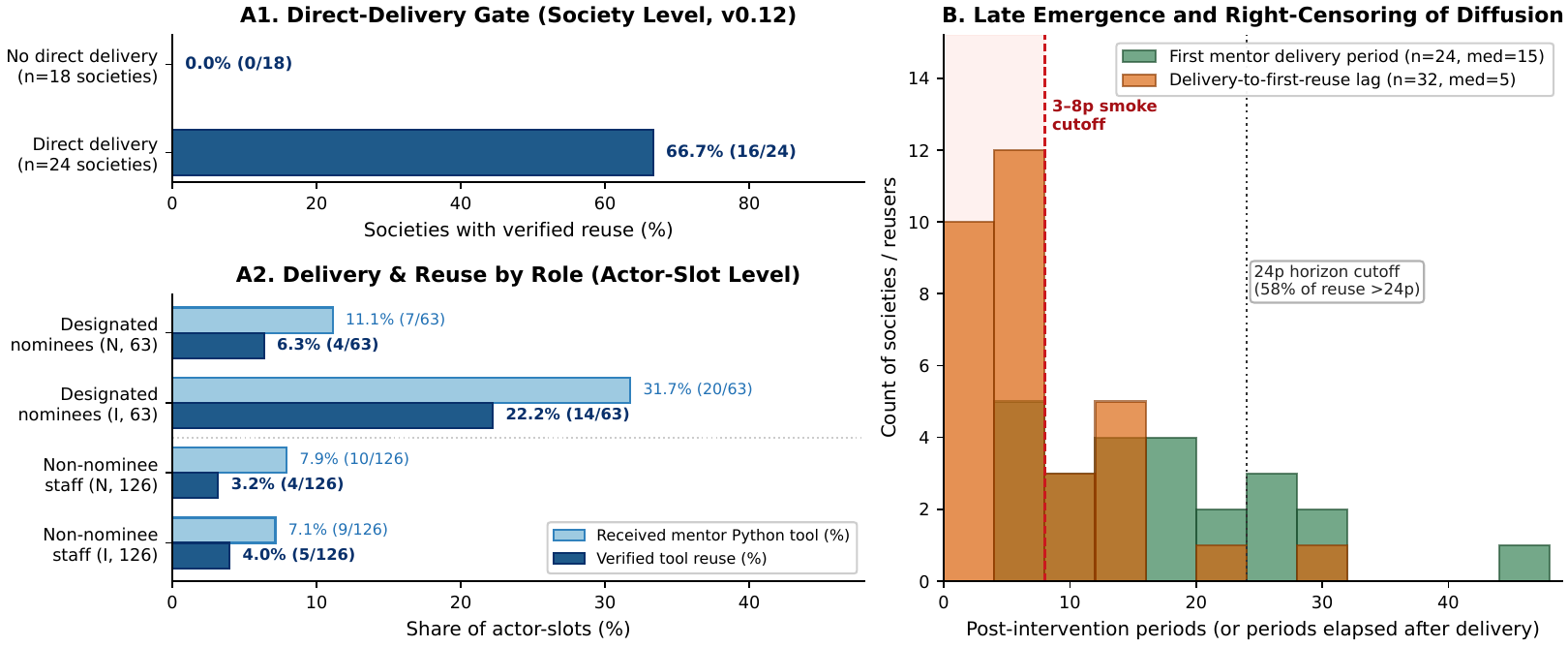}
\caption{Pathway structure and temporal dynamics of cross-author tool reuse in \texttt{v0.12} ($42$ societies). \textbf{A1:} Society-level direct-delivery gate: verified reuse never occurred without direct interpersonal tool delivery ($0/18$ vs.\ $16/24$ societies). \textbf{A2:} Actor-slot delivery and reuse by organizational role: arm $I$ was descriptively associated with more delivery and reuse among designated trainees ($63$ actor-slots per arm), with no corresponding difference among non-trainee staff ($126$ slots). \textbf{B:} Empirical distributions of first alumnus delivery ($n=24$ societies, calendar post-periods, median period $15$) and delivery-to-reuse lag ($n=32$ reusers, relative periods elapsed after delivery, median $5$ periods); the vertical $3$--$8$-period smoke and $24$-period horizon cutoffs apply to the calendar post-period axis (with $58\%$ denoting the $54/93$ total reuse events occurring after period~$24$), illustrating right-censoring at $24$ periods and no visibility inside $3$--$8$-period smoke windows.}
\label{fig:funnel}
\end{figure}

Tracing the full event pathway shows that reuse depended on direct delivery (Table~\ref{tab:funnel} and Figure~\ref{fig:funnel}A1):
\begin{itemize}
    \item \textbf{Zero Reuse via Passive Repository Discovery:} External alumni created Python tools in $32/42$ societies ($76.2\%$), and shared catalogues allowed publication and search in every condition. Nevertheless, among the $18$ societies where no Python artifact was directly attached to an interpersonal message to an internal actor, verified cross-author reuse was \textbf{$0/18$ ($0.0\%$)}. All $16$ reusing societies belonged to the $24$ societies with direct message-based delivery ($16/24 = 66.7\%$).
    \item \textbf{High Downstream Conversion Once Delivered---Especially Under Readiness Cues:} Across all $61$ internal recipients of a direct Python delivery, $39$ ($63.9\%$) invested effort to prepare the artifact in a ready sandbox and $32$ ($52.5\%$) achieved at least one verified correct execution ($66/93$ reuse events in \texttt{document\_register}, $21$ in \texttt{version\_lookup}, $6$ in \texttt{budget\_reconciliation}). Variants displaying explicit prerequisite readiness ($D$ and $E$) generated $60$ of the $93$ total reuse events ($33$ and $27$, vs.\ $7$--$15$ in $A$--$C$).
    \item \textbf{Contextual Pull-Push Rather Than Cold Broadcast:} The event logs of all $42$ societies ($161$ delivery messages to $61$ unique recipients; post hoc; Appendix Figure~\ref{fig:pitfalls}B) show how endogenous delivery worked. In arm $N$, $14/17$ ($82.4\%$) staff recipients had \emph{first granted a case-access request} to that alumnus, establishing bilateral contact and exposing an agency case. Across both arms, $54/61$ ($88.5\%$) recipients received an artifact that had \emph{already passed synthetic contextual tests on the recipient's own agency's cases} (\texttt{org0}--\texttt{org2}), and alumni sent an average of $2.6$ messages per recipient discussing assumptions and dictionary readiness. Tools tested solely on the alumnus's own external environment (\texttt{external0}/\texttt{external1}) accounted for \textbf{$0/61$ ($0.0\%$)} recipients. Prior testing on the recipient's own agency was common but not necessary for reuse: the other $7$ recipients, all arm-$I$ trainees, got tools tested on another focal agency's cases, and all $7$ later reused a peer tool, against $25/54$ of those whose tool had been tested locally. An earlier version of this audit (arXiv v1) covered the $30$ societies whose logs were then on disk ($41/45$ and $12/14$).
\end{itemize}

\subsection{Trainee Concentration and Self-Authored Tools}
At the society aggregate, arm $I$ exhibited higher descriptive reuse than arm $N$ ($10/21$ vs.\ $6/21$ societies; $20$ vs.\ $12$ reusers; $60$ vs.\ $33$ reuse events; $I > N$ in $8$ pairs, $N > I$ in $4$, $1$ nonzero tie, $8$ zero ties; arm totals in Table~\ref{tab:funnel}), though opposite in sign to the $7$-pair $48$-period subset ($N=24, I=10$ events; $21$ and $10$ under the funnel definition, Section~\ref{sec:latency}) and underpowered for society-level confirmatory testing. Disaggregating the $252$ internal actor-slots per arm ($63$ pre-designated trainee slots, $126$ non-trainee staff slots, $63$ manager slots) shows where these descriptive differences sit (Figure~\ref{fig:funnel}A2):
\begin{itemize}
    \item \textbf{Concentration on Designated Trainees:} In arm $N$, synthetic nominees were indistinguishable from other staff, receiving alumnus tools in $7/63$ ($11.1\%$) slots and reusing in $4/63$ ($6.3\%$). In arm $I$---where nominees shared lecture/clinic contact with alumni and received immediate program sandboxes---nominee delivery rose to $20/63$ ($31.7\%$; $+13$ net slots across $21$ pairs: $10$ pairs $I>N$, $2$ pairs $N>I$, $9$ ties) and verified nominee reuse to $14/63$ ($22.2\%$; $+10$ net slots: $6$ pairs $I>N$, $1$ pair $N>I$, $14$ ties).
    \item \textbf{No Corresponding Difference Among Non-Trainee Staff:} Non-nominee staff in the same three agencies received alumnus tools in $10/126$ ($7.9\%$) slots in $N$ and $9/126$ ($7.1\%$) in $I$, and reused in $4/126$ ($3.2\%$) and $5/126$ ($4.0\%$); managers received tools in $10/63$ slots in $N$ and $5/63$ in $I$ and reused in $4/63$ and $1/63$. Under slack workload, the package's descriptive association was confined to the trainees it directly connected to alumni.
    \item \textbf{Self-Authored Tools in $N$:} Internal employees wrote and executed their \emph{own} Python tools in $8/21$ ($38.1\%$) $N$ societies versus $3/21$ ($14.3\%$) $I$ societies, consistent with Markus's observation that reuse is least problematic when the reuser is also the producer \cite{markus2001}. Because both arms use the same model, a model-level self-preference \cite{panickssery2024} cannot by itself explain a difference between arms.
\end{itemize}

\subsection{Late Emergence and Horizon Censoring ($24$ vs.\ $48$ Periods)}
\label{sec:latency}
Figure~\ref{fig:funnel}B explains why three consecutive $24$-period generations (\texttt{v0.9}--\texttt{v0.11}) observed zero cross-author reuse. Because alumni first had to request case access, await an internal grant, inspect records, acquire a dictionary, write and test code, and message a recipient---after which the recipient still needed a ready sandbox ($0$--$2$ period delay), preparation, a current dictionary, and an arriving task of the matching family---first delivery in the $48$-period version spanned post-periods $4$ to $47$ (median period $15.0$), and the lag from delivery to first verified reuse spanned $1$ to $31$ periods (median $5.0$ periods). Consequently, among the $36$ societies reaching post-period $24$, only $7/36$ ($19.4\%$) had reused a peer tool by period $24$, doubling to $14/36$ ($38.9\%$) thereafter. Across all $42$ societies, $54/93$ ($58.1\%$) reuse events occurred after period $24$; in the $7$ pairs completing all $48$ periods, $30/34$ ($88.2\%$) occurred after period $24$ ($13/14 = 92.9\%$ in the $3$ strict-replay-matched pairs). These $7$-pair counts come from the cross-version recount; under the funnel definition used for the $93$ events, the same pairs give $31$ events ($N=21$, $I=10$), $30$ of them after period $24$. The three-event difference is three cross-author \texttt{run\_workflow} completions in \texttt{E-4102} $N$, which the cross-version recount includes alongside Python tools.

\section{Study 2: Prespecified High-Workload Confirmatory Test (\texttt{v0.16})}
\label{sec:study2}

\subsection{Prespecified Design and Stress-Test Scope}
Study~1 left an ambiguity unresolved: did the AI Champion package ($I$) fail to register effects on organizational output and peer reuse in the $48$-period version of Study~1 only because slack workload capped manual completion near $100\%$? To test this directly, we built Study~2 on a single architecture (Variant~$E$) and hash-froze it before any live API request. The protocol was first frozen on November~24, 2026, then amended after a review and refrozen on November~25, still before any live request. The amendment added one secondary contrast (reuse by non-trainee staff, $S_4$), two descriptives (training payback, $D_1$, and final backlog, $D_2$), the power statement, and the verbatim outcome readings; the primary test, the other three contrasts, the seeds, and the block count did not change. Three intermediate protocols held before their main runs are reported in Appendix~\ref{app:history}.

Each of $8$ matched blocks (\texttt{seeds 4501--4508}; $16$ societies) ran $2$ shared pre-intervention periods at baseline load ($2$ requests/agency/period, identical to Variant~$E$ in Study~1) and then branched into $N$ and $I$ across $48$ post-intervention periods under sustained overload ($6$ requests/agency/period $= 24$ manual effort units against $16$ internal capacity units per agency-period; $864$ post-arrivals per society). Benchmarked against official Korean civil-service overtime statistics \cite{mpm2025,mois2018overtime}, with a perceived-workload survey item as supporting context \cite{kossda2024}, this load exceeds the ratios implied by average overtime of non-field-duty officials ($1.10$--$1.18$ of $173.3$ standard monthly hours; national averages for 2016--2024 and a local average for 2017) and approximates the local field-duty average ($1.45$, 2017), operating as an \emph{upper-bound stress test} where unfinished work accumulates across all $48$ periods without headcount expansion or managerial triage.

At $n=8$ blocks ($2^8=256$ sign-flip permutations; minimum attainable two-sided $p=0.0078$), two-sided exact sign-flip testing---a Fisher--Pitman paired randomization test permuting the signs of numerical block differences $d_b = I_b - N_b$ with test statistic $|\sum_{b=1}^n s_b d_b|$ across $s_b \in \{-1,+1\}^n$, rather than an unweighted binomial sign test on $+/-/0$ counts---at $\alpha=0.05$ achieves $80\%$ power for large standardized paired effects ($d_z \ge 1.18$; $d_z \ge 1.31$ at $n=7$). With the $7$ blocks that completed, the minimum attainable two-sided $p$ is $2/2^7 = 0.0156$, above the first Holm threshold of $0.0125$, so no secondary contrast ($S_1$--$S_4$) could have been rejected whatever the data, and tied blocks put the minima for trainee reusers ($S_3$, $2$ ties) and non-trainee reusers ($S_4$, $3$ ties) at $0.0625$ and $0.125$. Their non-rejection is therefore a property of the design after the loss of one block, not a reading of the outcomes. Outcome readings for $I>N$, $I<N$, and non-rejection (\emph{inconclusive}, not evidence of zero effect) were embedded verbatim in the analyzer before execution.

Seven of eight blocks (\texttt{4501--4505, 4507, 4508}; $14$ societies) completed all $48$ post-periods with \textbf{$0$ sandbox timeouts and $7/7$ ($100\%$) exact byte-for-byte saved-response replay matches} (API volume, cost ledger, and transient-error recovery details in Appendix~\ref{app:replay}). One block (\texttt{seed 4506}) completed $41$ post-periods in both arms; in post-period $42$ (simulation round $43$), one prolific actor's observation in $I$ ($18$ society artifacts plus $505$ open requests) exceeded \texttt{max\_observation\_chars} ($90{,}000$), triggering the frozen zero-truncation guard. Preserving prespecification integrity, no code or limit was altered; Table~\ref{tab:v16} reports both the prespecified $7$-block $48$-period analysis and an $8$-block common-prefix sensitivity check through post-period $41$ (including \texttt{4506}).

\begin{table}[!htbp]
\centering
\caption{Study~2 (\texttt{v0.16}) confirmatory exact two-sided sign-flip tests and prespecified descriptives on Variant~$E$ under upper-bound overload ($L_2 = 1.5$). Primary analysis covers all $7$ blocks completing $48$ post-periods ($2^7=128$ permutations); the last column reports the $8$-block common-prefix sensitivity analysis through post-period $41$ (adding the interrupted block). No contrast was rejected ($P_1$ is inconclusive under the prespecified reading; at $n=7$, minimum two-sided $p=0.0156 > 0.0125$, so $S_1$--$S_4$ could not be rejected).}
\label{tab:v16}
\small
\resizebox{\linewidth}{!}{%
\begin{tabular}{@{}llrrrrrr@{}}
\toprule
ID & Endpoint ($I - N$ Contrast) & Mean $N$ & Mean $I$ & Mean $I-N$ & $+/-/0$ & Two-Sided $p$ (Holm $\alpha^*$) & $8$-Blk p1--41 ($\Delta, p$) \\
\midrule
$P_1$ & Post-support completions (p9--48) & $238.71$ & $232.57$ & $-6.14$ & $3/4/0$ & $0.391$ ($0.0500$) & $-4.38$ ($0.453$) \\
\midrule
$S_1$ & Cumulative completions (p1--48) & $299.43$ & $288.14$ & $-11.29$ & $2/5/0$ & $0.172$ ($0.0167$) & $-10.00$ ($0.117$) \\
$S_2$ & Internal reusers (0--12 / soc.) & $2.86$ & $4.14$ & $+1.29$ & $5/2/0$ & $0.141$ ($0.0125$) & $+0.75$ ($0.266$) \\
$S_3$ & Designated trainee reusers (0--3) & $0.57$ & $1.57$ & $+1.00$ & $4/1/2$ & $0.250$ ($0.0250$) & $+0.88$ ($0.250$) \\
$S_4$ & Non-trainee staff reusers (0--6) & $1.57$ & $1.29$ & $-0.29$ & $1/3/3$ & $0.625$ ($0.0500$) & $-0.38$ ($0.563$) \\
\midrule
$D_1$ & \multicolumn{7}{l}{Training payback: mean $\Delta$ completions $-5.14$ (p8) $\to -8.86$ (p24) $\to -11.29$ (p48); sustained payback in $2/7$ blocks.} \\
$D_2$ & \multicolumn{7}{l}{Terminal open backlog at p48: mean $575.86$ ($N$) vs.\ $587.14$ ($I$); paired $I - N = +11.29$ open requests.} \\
\bottomrule
\end{tabular}%
}
\vspace{0.2em}
{\footnotesize Note: $P_1$ is tested at $\alpha=0.0500$; Holm--Bonferroni thresholds ($\alpha^* = 0.05/4, 0.05/3, 0.05/2, 0.05/1$) apply across $S_1$--$S_4$ ordered by observed Fisher--Pitman sign-flip $p$-value on $|\sum s_b (I_b-N_b)|$; $S_2$ sums $S_3$, $S_4$, and the $3$ unprespecified agency manager slots per society (Figure~\ref{fig:v16}B). Post hoc, not prespecified: inverting the exact sign-flip test under a constant-shift assumption (where shifting $d_b$ by $\theta \ne 0$ converts observed zero ties into $-\theta$ residuals) gives $95\%$ intervals for the mean $I-N$ difference of $[-22.5, 9.5]$ tasks ($P_1$), $[-29.5, 4.0]$ ($S_1$), $[-1.0, 3.0]$ ($S_2$), $[-0.5, 3.0]$ ($S_3$), and $[-1.0, 0.5]$ reusers per society ($S_4$). They are reported for orientation only and do not change the prespecified readings.}
\end{table}

\begin{figure}[!tbp]
\centering
\includegraphics[width=\linewidth]{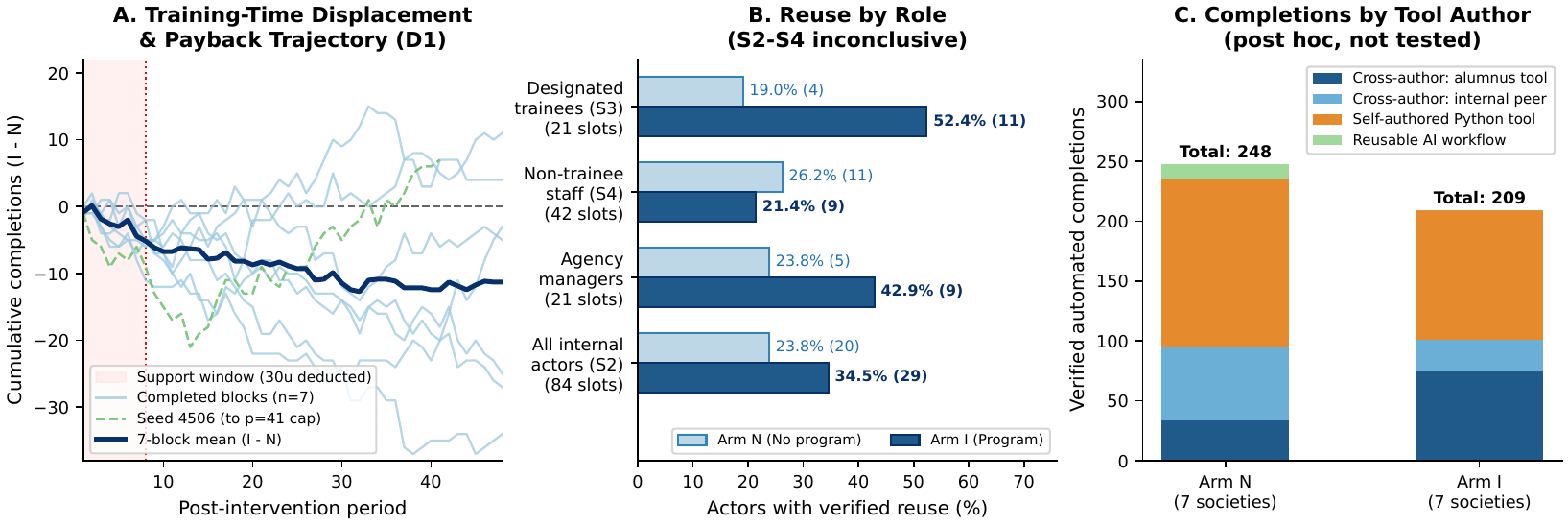}
\caption{Study~2 (\texttt{v0.16}) results under upper-bound overload ($L_2 = 1.5$, Variant~$E$). \textbf{A:} Deducting $30$ focal effort units during support periods $1$--$8$ depressed completions in every block (mean $-5.14$ at period $8$); only $2/7$ completed blocks achieved sustained cumulative payback by period $48$ ($D_1$, descriptive). \textbf{B:} Share of actors with verified cross-author reuse by role, $N \to I$: designated trainees $19.0\% \to 52.4\%$ ($S_3$, inconclusive), non-trainee operational staff $26.2\% \to 21.4\%$ ($S_4$, inconclusive), managers $23.8\% \to 42.9\%$ (not prespecified). \textbf{C:} Verified automated completions by tool author (post hoc, not tested): alumnus-authored reuse $34 \to 75$ events, internally authored reuse $61 \to 26$, self-authored execution $140 \to 108$.}
\label{fig:v16}
\end{figure}

\subsection{Confirmatory Tests and Payback Trajectories}
The overload removed the manual throughput ceiling: mean unused focal effort (as a share of effort left after scheduled training) dropped to $20.4\%$ ($N$) and $19.8\%$ ($I$), manual completions cleared only $30.6\%$ ($N$) and $29.9\%$ ($I$) of the $864$ arriving requests per society ($34.7\%$ and $33.3\%$ in total), and verified automated completions across the $7$ completed pairs reached $457$ ($248$ in $N$, $209$ in $I$), including $196$ verified cross-author Python reuse events ($95$ in $N$, $101$ in $I$; vs.\ $34$ across $7$ completed $48$-period pairs in Study~1, or $31$ under the funnel definition). No prespecified contrast was rejected (Table~\ref{tab:v16} and Figure~\ref{fig:v16}):
\begin{itemize}
    \item \textbf{Throughput After Support, and the Training Deficit:} During post-support periods $9$--$48$ under identical effort budgets, arm~$I$ completed $232.57$ tasks versus $238.71$ in $N$ ($I - N = -6.14$, $3$ blocks positive, $4$ negative, two-sided $p = 0.391$). This primary test ($P_1$) is inconclusive. During support periods $1$--$8$, the $30$-unit training deduction produced a completion deficit in all $7$ blocks (mean $-5.14$ at period $8$); the mean deficit was $-8.86$ at period $24$ and $-11.29$ at period $48$ (cumulative completions, $S_1$: $p = 0.172$, inconclusive; Figure~\ref{fig:v16}A), leaving $11.29$ more open requests in $I$ at period $48$ (final backlog, $D_2$). Cumulative completions in $I$ overtook $N$ for good in only $2/7$ blocks (\texttt{4504} at period $23$; \texttt{4505} at period $21$; training payback, $D_1$).
    \item \textbf{Reuse by Role, All Inconclusive:} Designated trainees with verified cross-author reuse went from $4/21$ ($19.0\%$) slots in $N$ to $11/21$ ($52.4\%$) in $I$ ($S_3$: $+1.00$ per society; $4$ positive, $1$ negative, $2$ ties; $p = 0.250$). Total internal reusers went from $20/84$ ($23.8\%$) to $29/84$ ($34.5\%$) ($S_2$: $+1.29$; $5$ positive, $2$ negative; $p = 0.141$ against Holm $\alpha^* = 0.0125$); manager reusers from $5/21$ to $9/21$. Non-trainee operational staff went from $11/42$ ($26.2\%$) in $N$ to $9/42$ ($21.4\%$) in $I$ ($S_4$: $-0.29$; $1$ positive, $3$ negative, $3$ ties; $p = 0.625$; Figure~\ref{fig:v16}B). The directions are $I > N$ for trainees and $I < N$ for other staff, but with $7$ blocks the design cannot distinguish either from zero.
    \item \textbf{Sensitivity:} In the $8$-block common-prefix analysis through post-period $41$, every contrast had the same direction and the same non-rejection as in the primary analysis (Table~\ref{tab:v16}, rightmost column).
\end{itemize}

\subsection{Pathway Decomposition (Post Hoc)}
Decomposing the $14$ completed societies (post hoc; Section~\ref{sec:epistemic}) traces where reuse originated. First, interpersonal delivery remained the main channel under overload: $44/49$ ($89.8\%$) internal reusers had received a Python artifact directly via message ($32$ from an external alumnus---$10$ in $N$, $22$ in $I$---and $12$ only from an internal colleague---$7$ in $N$, $5$ in $I$), while $5/49$ ($10.2\%$; $3$ in $N$, $2$ in $I$) reused tools found only through the repository, compared with none in the $48$-period version of Study~1. Second, the composition of automated completions differed by arm (Figure~\ref{fig:v16}C): reuse of alumnus-authored tools numbered $34$ events in $N$ and $75$ in $I$; reuse of internally authored tools $61$ in $N$ ($21$ nominee-authored, $40$ by other staff and managers) and $26$ in $I$ ($6$ and $20$); and self-authored Python executions $140$ in $N$ (plus $13$ reusable AI workflow completions) and $108$ in $I$ ($0$ workflow completions). A separate recount (post hoc) of non-nominee internal actors reusing a nominee-authored or nominee-delivered tool across the $7$ blocks totaled $4$ actors in $N$ and $2$ in $I$ ($0.43$ per society overall). Two cautions apply: alumni had no task queue of their own in either arm (Section~\ref{sec:entities}), so alumnus-authored reuse reflects discretionary alumni capacity that real graduates may not have, and these descriptive arm totals should not be read as substitution or crowding out.

\section{Study 3: Second-Generation Confirmatory Test With Busy Alumni and Hub-Leader Bundle (\texttt{v2.0})}
\label{sec:study3}

\subsection{Second-Generation Redesign and Bundled Intervention ($I$)}
Studies~1 and~2 left open whether the sparse spread of internally built tools reflected two structural simplifications of the first-generation model rather than organizational friction: (i) external alumni held zero tasks of their own, functioning as full-time external developers rather than working civil servants, and (ii) the $30$-unit course deduction in arm~$I$ removed manual capacity without giving trainees a workshop mechanism to build tools for their own agency, nor did arm~$I$ include hub-leader role expectations or cross-agency practitioner exchanges (Table~\ref{tab:mapping}). We therefore implemented and hash-froze a second-generation environment and intervention under a pre-committed \emph{hard stop}: whatever the outcome of this single $20$-block run, no further simulation precedes manuscript submission and field work.

\textbf{Baseline Environment (Shared by $N$ and $I$).} Retaining Variant~$E$'s action and verification mechanics ($35$ schema operations including \texttt{join\_exchange}, available in the menu only during arm-$I$ exchange periods; identical system prompt across $N$ and $I$, which appends one paragraph to the Study~2 prompt describing alumni queues, earmarked workshop effort, and optional exchanges), the new environment changes three baseline conditions:
\begin{enumerate}
    \item \textbf{Working External Alumni:} \texttt{external0} and \texttt{external1} each receive their own agency's service queue across all four task families with $8$-period rotating dictionaries (\texttt{ref-external0-vK}, \texttt{ref-external1-vK}) at the same per-capita demand ratio as focal staff ($1$ request in pre-period $1$, and $9$ requests every $8$ post-periods $= 1.125$/period, or $54$ post-arrivals per alumnus). Alumni persona prompts frame them as prior-year AI Champion graduates responsible for their own agency's queue while free to accept or decline external requests; cross-agency submission barriers remain unchanged.
    \item \textbf{Calibrated Clerical Overtime Load ($L_1 = 1.125$):} Grounded in national and local overtime statistics for non-field-duty officials ($1.10$--$1.18$ of $173.3$ standard monthly hours, from national averages for 2016--2024 and a local average for 2017 \cite{mpm2025,mois2018overtime}; $58.7\%$ of $6{,}075$ surveyed general civil servants, unweighted, rated their workload high or very high \cite{kossda2024}), each focal agency receives alternating $4$ and $5$ requests per post-period (mean $4.5$/period $= 18$ manual effort units against $16$ internal capacity units; $216$ post-arrivals/agency, $648$/society).
    \item \textbf{Selective Observation Trimming:} So that a long observation does not end a block, as happened once in Study~2, and without raising the $90{,}000$-character bound, an observation that would exceed the bound drops the oldest entries of its optional history lists (past outcomes, messages, tool-usage rows, course materials, bodies of known tools, knowledge sources, held reference documents, and agenda updates, in that order) and records each omission. Inspected case payloads with their embedded dictionaries, the readiness summary, and the new status fields are never trimmed, and the run still stops if those alone exceed the bound.
\end{enumerate}

\textbf{Program-Inspired Bundle ($I$; $I_{\text{v2}}$ and ``Current-Programme Bundle'' in the Frozen Plan).} The bundle is our stylization of published program elements, not a replica of the program as it is run. Alongside the inherited cohort/alumnus introductions, scheduled alumnus guest lectures ($2$ units deducted per lecture from the alumnus's budget), and immediate nominee sandboxes ($+4$ agency slots in periods $1$--$8$), arm~$I$ adds three grounded components---explicitly \emph{excluding} protected diffusion time and sharing incentives:
\begin{itemize}
    \item \textbf{\texttt{C1} Own-Agency Tool Workshop (Post-Periods $1, 3, 5, 7, 8$):} Rather than vanishing, the $2$ course/clinic effort units deducted in each of those five periods ($10$ units/nominee, $30$/society) become period-expiring \texttt{workshop\_effort}, spent before \texttt{general\_effort} (with seamless spillover into \texttt{general\_effort} for multi-unit actions) strictly on own-agency learning and development (\texttt{inspect} on own-agency cases, \texttt{read\_reference} on own-agency dictionaries, \texttt{ask\_ai}, \texttt{study\_material}, \texttt{search}, \texttt{retrieve}, \texttt{write\_artifact}, \texttt{revise\_artifact}, \texttt{test\_artifact}, \texttt{test\_workflow}, \texttt{prepare\_artifact}, and artifact/reference \texttt{invest\_work}/\texttt{finish\_work}). Routine completions (\texttt{submit}, \texttt{submit\_ai}, \texttt{run\_artifact}, \texttt{run\_workflow}), cross-agency case access, and \emph{all sharing or networking operations} (\texttt{message}, \texttt{publish}, \texttt{share\_reference}, \texttt{contribute\_demo}, \texttt{discover\_contact}) are blocked from \texttt{workshop\_effort}, preserving $4$ total units per period and zero protected time for diffusion.
    \item \textbf{\texttt{C2} Hub-Leader Role and Directory Label (From Post-Period $1$):} The hub-leader title and the sharing of leader activities at continuing-education sessions come from MOIS program materials \cite{course2026,databus}; the role statement itself was drafted by us to avoid evaluative or directive wording (approved by the principal investigator; not independently reviewed). Nominees see---\emph{``You are your organization's AI Champion (hub leader). The role is expected to serve as a hub for the use of AI in your organization and across the public sector. After certification, leader activities are shared at continuing-education sessions''}---without evaluation or scoring pressure, and carry an \texttt{"AI Champion (hub leader)"} label in peer and alumnus directories.
    \item \textbf{\texttt{C3} Standing Cross-Agency Public-AX Exchanges ($5$ Sessions at Post-Periods $9, 17, 25, 33, 41$):} Loosely modeled on a government-backed unconference \cite{pubaxuc} (the session count, the $8$-period cadence, and what participants exchange are uncalibrated modeling assumptions), all $14$ actors ($12$ internal + $2$ alumni) may optionally invoke \texttt{join\_exchange} ($2$ general effort units), submitting one experience or question ($600$-char cap) and optional descriptions ($200$-char cap) of own-agency tools. Passive listening is disallowed; participants receive persistent mutual contacts and next-period summaries of topics and tool descriptions, but \emph{executable code itself is not transferred}. The program runs exchange events of its own, a champion network workshop in June 2026 and online case-sharing sessions from October 2026 \cite{championnetwork2026}; they were not used in this design.
\end{itemize}

\textbf{Sample Size, Completion, and Pre-Analysis Lock.} Fixing $20$ matched blocks (\texttt{seeds 5001--5020}; $40$ societies) provided $0.811$ conditional reference power for a $+\lambda = 1.0$ reuser/society shift over Study~2's post-hoc baseline for the same kind of reuse ($0.43$/society), with the explicit pre-freeze caveat that baseline levels could shift under overtime-level load and working alumni. Following an excluded $10$-period mechanical smoke block (\texttt{seed 5000}) and a pre-committed stage-one check reading only execution metrics after the first $4$ blocks, all runs executed on \texttt{gpt-6-luna} via the OpenAI Responses API \texttt{flex} service tier \cite{openaipricing} (API traffic, cost ledger, retry recovery, and commit hashes in Appendix~\ref{app:replay}). Nineteen of twenty blocks (\texttt{5001--5013, 5015--5020}; $38$ societies) completed all $48$ post-periods with \textbf{$0$ sandbox timeouts and $19/19$ ($100\%$) strict saved-response replay matches}. One block (\texttt{seed 5014}) stopped in arm~$N$ during post-period $28$ ($N=27, I=28$ completed post-periods) when a single response hit \texttt{max\_output\_tokens} ($4{,}096$, of which $3{,}866$ were reasoning tokens); under the frozen terminal-response rule it was not resent, and its exclusion was locked in a time-stamped pre-analysis record before the frozen analyzer was executed once on verified event-log copies.

\begin{table}[!htbp]
\centering
\caption{Study~3 (\texttt{v2.0}) confirmatory exact two-sided sign-flip tests and prespecified execution checks and descriptives across all $19$ completed blocks ($38$ societies; $100\%$ strict replay match, making the strict-replay sensitivity check identical) under calibrated overtime load ($L_1 = 1.125$) with working external alumni.}
\label{tab:v20}
\small
\resizebox{\linewidth}{!}{%
\begin{tabular}{@{}llrrrrrl@{}}
\toprule
ID & Endpoint ($I - N$ Contrast) & Mean $N$ & Mean $I$ & Mean $I-N$ & $+/-/0$ & $p$ (Holm $\alpha^*$) & Decision \\
\midrule
$P_1$ & \texttt{E1\_self}: champ.-built reusers (0--9) & $0.105$ & $0.263$ & $+0.158$ & $3/2/14$ & $0.688$ ($0.0500$) & Inconcl.$^*$ \\
\midrule
$S_1$ & \texttt{E1\_hub}: built/relayed reusers (0--9) & $0.105$ & $0.421$ & $+0.316$ & $5/2/12$ & $0.266$ ($0.0500$) & Inconcl. \\
$S_2$ & Non-nominee staff reusers (0--6) & $0.053$ & $0.368$ & $+0.316$ & $3/0/16$ & $0.250$ ($0.0250$) & Inconcl. \\
$S_3$ & Cross-org reuse events (incl.\ alumni) & $0.000$ & $7.421$ & $+7.421$ & $9/0/10$ & $0.0039$ ($0.0125$) & \textbf{Reject}$^\dagger$ \\
$S_4$ & Post-support completions (p9--48) & $242.42$ & $237.47$ & $-4.95$ & $4/12/3$ & $0.188$ ($0.0167$) & Inconcl. \\
\midrule
\multicolumn{8}{@{}l}{\textbf{Execution Checks ($I$, 19-Block Pooled):} Workshop spend $331/570 = 58.1\%$ ($\ge 50\%$ met);} \\
\multicolumn{8}{@{}l}{\quad $95$ exchanges: champ.\ $31.2\%$ ($<40\%$), alumni $4.2\%$ ($<25\%$), others $33.1\%$ ($\ge 10\%$); $0$ timeouts.} \\
\multicolumn{8}{@{}l}{\textbf{Prespecified Descriptives (19-Block Totals / Mean Trajectory, Untested):}} \\
\multicolumn{8}{@{}l}{\quad Reuse events: $14$ ($N$: $4$ champ., $0$ alum., $10$ oth.) vs.\ $180$ ($I$: $26$ champ., $137$ alum., $17$ oth.).} \\
\multicolumn{8}{@{}l}{\quad Same-/other-org reach: \texttt{E1\_self} $2/0$ vs.\ $5/0$; \texttt{E1\_hub} $2/0$ vs.\ $8/0$. Self-tool runs: $317$ vs.\ $349$.} \\
\multicolumn{8}{@{}l}{\quad Py tools built: champ.\ p1--8 $2$ vs.\ $5$, p9--48 $18$ vs.\ $17$; other int.\ $33$ vs.\ $32$; alumni $0$ vs.\ $6$.} \\
\multicolumn{8}{@{}l}{\quad Reused champ.\ deliveries (any sent tool): $1$ req., $1$ unsolic.\ ($N$) vs.\ $0$ req., $6$ unsolic.\ ($I$). Sharing effort: $179$u vs.\ $366$u.} \\
\multicolumn{8}{@{}l}{\quad Focal completions: $5{,}792$ ($304.84$) vs.\ $5{,}630$ ($296.32$); $\Delta$ $-3.58$ (p8) $\to$ $-7.58$ (p24) $\to$ $-8.53$ (p48);} \\
\multicolumn{8}{@{}l}{\quad payback in $5/19$ blocks; backlog $343.16$ vs.\ $351.68$. Alumni comp.: $1{,}516$ vs.\ $1{,}489$ (backlog $536$ vs.\ $563$).} \\
\bottomrule
\end{tabular}%
}
\vspace{0.2em}
{\footnotesize $^*$Verbatim prespecified reading for $P_1$: \emph{``Inconclusive at this number of blocks: the additional effect of the current-programme bundle cannot be judged. This is not evidence of no effect. Execution checks fell below the prespecified thresholds, so the treatment may not have been taken up.''} $^\dagger$$S_3$ establishes a bundled increase in cross-agency reuse events ($0 \to 141$ total across $19$ blocks), but descriptively $137$ of those $141$ events ($137/180$ of all reuse events in $I$) were runs of alumnus-authored tools, the alumni's organizations counting as separate agencies, and no non-champion colleague in another agency reused a champion-built tool in either arm; the other $4$ events were one block's runs by another agency's champion.}

{\footnotesize Post hoc, not prespecified: exact two-sided $p$-values use Fisher--Pitman paired sign flips on numerical block differences $d_b = I_b - N_b$ with statistic $|\bar{d}|$ (not an unweighted binomial sign test on $+/-/0$ counts). Inverting that sign-flip test under a constant-shift assumption gives $95\%$ intervals for the mean $I-N$ difference of $[-0.20, 0.57]$ colleagues per society ($P_1$), $[-0.12, 0.77]$ ($S_1$), $[0.00, 0.66]$ ($S_2$), $[2.75, 12.20]$ events ($S_3$), and $[-12.42, 2.62]$ completions ($S_4$). With this many tied blocks the constant-shift assumption is a rough approximation: shifting all $19$ blocks by any $\Delta_0 > 0$ turns the $14$ $(0,0)$ ties in $P_1$ into $-\Delta_0$ negative residuals, so $[-0.20, 0.57]$ rules out a \emph{uniform additive shift} of $+1.0$ colleague in every block rather than a sparse zero-inflated shift concentrated in active tool-producing societies; likewise, the lower bound of $0.00$ for $S_2$ only reflects that no block had $I<N$ and is not a positive finding. They are for orientation only and do not change the prespecified readings.}
\end{table}

\begin{figure}[!tbp]
\centering
\includegraphics[width=\linewidth]{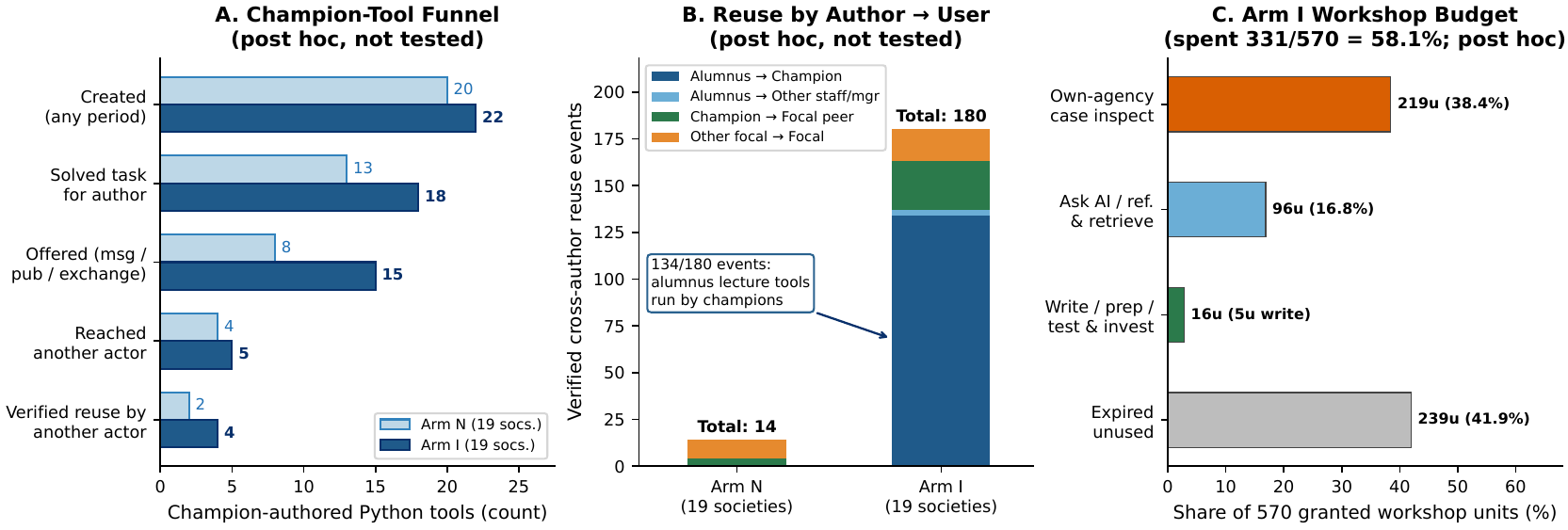}
\caption{Study~3 (\texttt{v2.0}) pathway and workshop-budget diagnostics across $19$ completed blocks ($38$ societies; post hoc). \textbf{A:} Funnel of champion-authored Python tools ($N=20$, $I=22$): in arm~$I$, $18$ tools solved a real task for their author and $15$ were offered (mostly as metadata at exchanges or in catalogues), but only $5$ ever reached another actor and $4$ were reused by one: $3$ by the $5$ colleagues counted in $P_1$ (\texttt{E1\_self}: $2 \to 5$ colleagues, $p=0.688$, inconclusive) and $1$ by another agency's champion. \textbf{B:} Verified cross-author reuse events by author-to-user pair ($N=14$, $I=180$): $134/180$ ($74.4\%$) events in $I$ were champions executing alumnus tools delivered at scheduled guest lectures; these make up most of the $141$ cross-organization events counted by the prespecified $S_3$ contrast ($p=0.0039$; in $I$, the $26$ champion-authored reuse events comprise $22$ by same-agency colleagues and $4$ by another agency's champion). \textbf{C:} Allocation of the $570$ granted \texttt{workshop\_effort} units in arm~$I$: $331$ units ($58.1\%$) were spent, clearing the $50\%$ execution threshold, but $219$ units ($66.2\%$ of spent workshop effort) went to \texttt{inspect} on own-agency cases and only $5$ units ($1.5\%$) to \texttt{write\_artifact}.}
\label{fig:v20}
\end{figure}

\subsection{Confirmatory Contrasts, Execution Checks, and Prespecified Descriptives}
Table~\ref{tab:v20} reports the single prespecified confirmatory analysis:
\begin{itemize}
    \item \textbf{Colleague Reuse of Champion-Built Tools (Primary Test, $P_1$) Inconclusive, With Many Ties at Zero:} Non-nominee internal colleagues ($0$--$9$ per society; $171$ slots per arm across $19$ blocks) who completed at least one verified task with a champion-authored Python tool averaged $0.105$ in $N$ ($2/171$ colleagues) and $0.263$ in $I$ ($5/171$), for a paired difference of $+0.158$ ($3$ blocks $I>N$, $2$ $I<N$, $14$ tied; exact two-sided $p = 0.688$). Because $14/19$ blocks were tied (predominantly at $0$), only $5$ blocks carried a nonzero sign---below the $6$-block minimum required for two-sided $p \le 0.05$ ($2/2^5 = 0.0625$). Orientationally, inverting the exact sign-flip test (post hoc) yields a $95\%$ interval of $[-0.20, 0.57]$ colleagues per society (Table~\ref{tab:v20}), ruling out a uniform additive shift of $+1.0$ colleague per society across every block while leaving smaller or sparse zero-inflated effects in either direction open. The result is therefore reported as inconclusive, with the prespecified take-up caveat, because champion ($89/285 = 31.2\%$ vs.\ $40\%$ threshold) and alumnus ($8/190 = 4.2\%$ vs.\ $25\%$) participation across the $95$ held exchanges fell below prespecified benchmarks, even though workshop budget utilization ($331/570 = 58.1\% \ge 50\%$) and non-champion peer exchange attendance ($283/855 = 33.1\% \ge 10\%$) met theirs. These benchmarks were set before execution without an empirical basis, so the caveat marks attendance below an arbitrary line rather than a validated take-up criterion.
    \item \textbf{Secondary Contrasts (Three Inconclusive; Cross-Agency Reuse Rejected):} Including colleagues who reused tools relayed via a champion's message ($S_1$, $0.105 \to 0.421$, or $2 \to 8$ colleagues; $5/2/12$, $p = 0.266$), restricting to non-nominee operational staff ($S_2$: $0.053 \to 0.368$, or $1/114 \to 7/114$ slots; $3/0/16$, $p = 0.250$), and comparing post-support focal completions in periods $9$--$48$ ($S_4$: $242.42$ vs.\ $237.47$, $I-N = -4.95$; $4/12/3$, $p = 0.188$) were all inconclusive after Holm adjustment. By contrast, verified cross-agency reuse events, counting both internal and alumni organizations ($S_3$), rose from $0.000$ ($0$ events across $19$ societies) in $N$ to $7.421$ ($141$ events) in $I$ ($9$ blocks $I>N$, $0$ $I<N$, $10$ tied; two-sided $p = 0.0039 \le \alpha^* = 0.0125$).
    \item \textbf{What Rose and What Stalled (Prespecified Descriptives):} The rise in cross-agency reuse came almost entirely from alumnus-built tools; champion-built tools did not reach non-champion colleagues in other agencies. Three untested descriptive totals show this. First, alumni carried their own overtime-level workload as designed: across $2{,}052$ arriving external tasks ($108$/block), alumni completed $1{,}516$ ($73.9\%$, end backlog $536$) in $N$ and $1{,}489$ ($72.6\%$, backlog $563$) in $I$, authoring $0$ post-period Python tools and generating $0$ reuse events in $N$ ($34$ in Study~2's arm $N$, a descriptive cross-generation contrast in which workload and package also differ).

    \smallskip
    Second, of the $180$ reuse events in $I$ (vs.\ $14$ in $N$), $137$ ($76.1\%$) were alumnus-authored ($26$ champion-authored, $17$ other-internal), whereas \emph{cross-agency reach of champion-built and champion-relayed tools was $0$ in both $N$ and $I$}---every colleague who reused a champion-built tool ($2$ vs.\ $5$) or a champion-built or relayed one ($2$ vs.\ $8$) belonged to the champion's own agency. Both measures count non-champion colleagues only. All $137$ alumnus-authored events ($25$ tool--user pairs across $25$ internal users) are among the $141$ cross-agency events ($26$ pairs across $26$ users), because the alumni's organizations count as separate agencies; the other $4$ occurred in one arm-$I$ block, where the post-hoc trace shows a champion-built tool sent via the course clinic demo (\texttt{contribute\_demo}) and run four times by another agency's champion.

    \smallskip
    Third, champions saved almost the same number of Python tool versions across arms ($2$ vs.\ $5$ in periods $1$--$8$; $18$ vs.\ $17$ in periods $9$--$48$; $20$ vs.\ $22$ total, or $13$ vs.\ $18$ distinct tools once revisions are grouped, post hoc), spent $179$ ($N$) vs.\ $366$ ($I$) effort units on sharing and exchanges, completed $1{,}432$ vs.\ $1{,}371$ tasks personally, and of the champion deliveries that were later reused, $1$ of $2$ in $N$ and $0$ of $6$ in $I$ followed a recipient's request (the rest were unsolicited). Across focal agencies, cumulative completions averaged $304.84$ ($N$) vs.\ $296.32$ ($I$) of $648$ arrivals, leaving a mean deficit of $-3.58$ at period $8$ and $-8.53$ at period $48$ (sustained payback in $5/19 = 26.3\%$ of blocks).
\end{itemize}

\subsection{Diffusion Funnel and Workshop-Effort Audit (Post Hoc)}
After locking the prespecified Study~3 results, a read-only funnel audit (post hoc; Section~\ref{sec:epistemic}; Figure~\ref{fig:v20}) traced where tool spread stalled across the $57$ champions per arm ($19$ blocks $\times 3$):
\begin{enumerate}
    \item \textbf{Upstream Losses at Tool Creation and Direct Sending:} Most champions built no tool, and most tools that were built never reached a colleague.

    \smallskip
    \emph{Building.} Only $12/57$ ($21.1\%$) champions in $N$ and $18/57$ ($31.6\%$) in $I$ ever created a Python tool ($20$ and $22$ tools). These counts, used throughout this section and in Figure~\ref{fig:v20}A, treat each saved revision as a separate tool; grouping revisions of the same tool leaves $13$ distinct tools in $N$ and $18$ in $I$.

    \smallskip
    \emph{Offering.} In $I$, $18/22$ tools ($13/20$ in $N$) passed the author's test batch and solved a real task for the author, and $15/22$ were offered ($8/20$ in $N$, including $1$ test-passed tool published at period~$46$ without a live author run; Table~\ref{tab:v20_trace}), mainly by listing descriptions at exchanges or publishing to catalogues (in $I$: $12$ listed at an exchange, $12$ published, $4$ attached to a message; $11$ of the $15$ never attached to any message; clinic demos count as messages here).

    \smallskip
    \emph{Handing over.} Because exchange listings share metadata and contacts without transferring code, \textbf{only $5/22$ champion tools in $I$ ever reached another actor} ($4/20$ in $N$). Across all $19$ blocks, champions sent their own Python tool directly to only $6$ distinct tool--recipient pairs in $I$ ($4$ by message and $2$ through a clinic demo) and $4$ in $N$; among those pairs, $5/6$ recipients prepared the tool and $4/6$ achieved verified reuse ($3/4$ and $2/4$ in $N$). Of the $5$ colleagues in $I$ who reused a champion-built tool, $3$ had received it by message and $2$ found it in the catalogue.

    \smallskip
    Appendix~\ref{app:reconcile} reconciles these counts with Table~\ref{tab:v20}. No Python tool of any author class was revised into a derivative copy by another actor ($0/70$ in $N$, $0/77$ in $I$, including $17$ shared pre-period alumnus tools), so the limitation stated in the analysis plan---that modified copies are not counted as reuse---did not affect Study~3.
    \item \textbf{Guest Lectures Behind the Rise in Cross-Agency Reuse:} Alumni had built $17$ Python tools during the $2$ shared pre-intervention periods, before their own workload began (plus $0$ post-period tools in $N$ and $6$ in $I$). Under working-alumnus load in $N$, none of those $17$ pre-period tools produced a single cross-author reuse event (arm~$N$'s $14$ events all used internally built tools). In $I$, scheduled alumnus guest lectures directly delivered $8$ alumnus tools to trainee cohorts, and all $8/8$ achieved verified reuse across multiple post-periods ($134$ runs by champions and $3$ by other internal users; Figure~\ref{fig:v20}B; full flows in Appendix~\ref{app:reconcile}). Champions also forwarded alumnus tools in $12$ messages, consistent with the gap between the $8$ colleagues who reused a champion-built or relayed tool and the $5$ who reused a champion-built one. The lecture slot is a scheduled duty whose instruction asks the alumnus to choose a concrete contribution or decline and says that an artifact may be attached, so this handover is partly prompted by the design (Section~\ref{sec:limitations}).
    \item \textbf{Workshop Budget Spent Mostly on Case Inspection:} Although arm~$I$ spent $331/570$ ($58.1\%$) granted \texttt{workshop\_effort} units, $219/331$ ($66.2\%$ of spent units; $38.4\%$ of granted) went to \texttt{inspect} on own-agency service requests and $73$ ($22.1\%$) to \texttt{ask\_ai}, whereas only $5$ units ($1.5\%$ of spent; $0.9\%$ of granted) went to \texttt{write\_artifact} ($21$ to \texttt{read\_reference}, $2$ to \texttt{retrieve}, $7$ to \texttt{prepare\_artifact}, and $4$ across \texttt{test\_artifact} and \texttt{invest\_work}; Figure~\ref{fig:v20}C). \texttt{inspect} ($1$ unit) was permitted so that trainees could examine agency schemas during workshops, and it took two-thirds of the workshop effort that was used. The logs do not show what those inspections were for; champions built $5$ tools in the workshop periods.
    \item \textbf{Unspent Champion Effort Alongside Scarce Handover:} Champions left $1{,}892$ ($17.3\%$, $N$) vs.\ $2{,}283$ ($20.9\%$, $I$) of their $10{,}944$ post-period effort units unused. Excluding $239$ expired \texttt{workshop\_effort} units, which could not be used for sharing, the $I$ figure is $2{,}044$ ($18.7\%$ of total effort, $19.7\%$ of general effort). They spent only $186$ ($N$) vs.\ $373$ ($I$) units on all sharing and contact operations, although sending a message costs $1$ unit (full breakdown in Appendix~\ref{app:reconcile}). Low direct sending thus coexisted with unspent effort---a descriptive pattern that cannot reveal how agents or humans would respond to formally protected diffusion time.
\end{enumerate}

\subsection{Trace Analysis: Logged Rationales Around Handover and Adoption Stalls (Post Hoc)}
\label{sec:v20_trace}
Aggregate funnel counts show \emph{where} spread stopped in Study~3, but not what agents logged when deciding next actions. Because every \study{} decision logs the agent's structured \texttt{brief\_reason}, \texttt{memory\_note}, and subsequent action trajectory, we ran a read-only trace audit (post hoc; zero new API calls) across all $19$ completed Study~3 blocks, classifying all $42$ champion-built Python tools ($20$ in $N$, $22$ in $I$), all non-building champions ($45$ in $N$, $39$ in $I$), and all $60$ direct Python-tool delivery pairs across all author classes ($35$ reused vs.\ $25$ not reused; Table~\ref{tab:v20_trace}). Logged rationales are LLM decision texts paired with observed subsequent actions, not causal proof of internal mechanisms or verified human motives; with that caveat, three patterns appear:

\begin{table}[!htbp]
\centering
\caption{Study~3 (\texttt{v2.0}) trace classification of all champion-built Python tools ($N=20$, $I=22$), non-building champions ($N=45$, $I=39$), and non-reused direct tool-delivery pairs across all author classes ($25$ of $60$ total direct pairs; post hoc).}
\label{tab:v20_trace}
\footnotesize
\setlength{\tabcolsep}{4pt}
\begin{tabularx}{\linewidth}{@{}lrrY@{}}
\toprule
Trace Cohort & Arm $N$ & Arm $I$ & Dominant Logged Rationale \& Subsequent Trajectory \\
\midrule
\multicolumn{4}{@{}l}{\textbf{A. All Champion-Built Python Tools ($N=20$, $I=22$; mutually exclusive)}} \\
Failed / unvalidated drafts & $5$ & $4$ & Held back until testing passed (\emph{``keep the solver out of service use until it passes tests''}); $0$ offered on any channel. All $4$ in $I$ were earlier versions of tools that later worked. \\
Passive offer only (pub./exch.) & $5^*$ & $11$ & Treated catalogue/exchange listing as sufficient (\emph{``makes the tested tool available''}); returned to queue; $7/11$ ($I$) sent other messages without attaching the tool; only $1/11$ ($I$, reused) and $1/5$ ($N$, prepared at p$46$, never run) pulled via catalogue. \\
Kept strictly private & $7^*$ & $3$ & Framed as personal queue aid (\emph{``private solver''}); subsequent peer messages sent manual case answers, not code. \\
Sent directly & $3$ & $4$ & Noted publication lacked uptake evidence, invited colleague review, or answered an explicit request ($1$ in $I$ by clinic demo only). \\
\midrule
\multicolumn{4}{@{}l}{\textbf{B. Non-Building Champions ($N=45/57$, $I=39/57$)}} \\
Inspected a case in p$1,3,5,7,8$ & $45$ & $39$ & Every non-builder logged at least one \texttt{inspect} in the workshop periods, in $N$ (no workshop) as in $I$, so this does not separate the arms. \\
Reused another actor's tool & $0$ & $17$ & In $I$, $43.6\%$ of non-builders reused an alumnus ($14$) or peer ($3$) tool instead. \\
\midrule
\multicolumn{4}{@{}l}{\textbf{C. Non-Reused Direct Delivery Pairs (All Author Classes: $25/60$ pairs; $12$ in $N$, $13$ in $I$)}} \\
Prepared \& passed tests, no run & $4$ & $1$ & Verified tool synthetically, then hit horizon end, pending references, or edge-case caution (\emph{``the solver's tie behavior remains unspecified''}). \\
Prepared only (no test/run) & $2$ & $3$ & All $5/5$ arrived in post-periods $39$--$45$; hit pending references or horizon end. \\
Not prepared, late arrival (p$39$--$48$) & $4$ & $6$ & Received in final $10$ periods with insufficient time for setup and matching task recurrence. \\
Not prepared, earlier (p$1$--$38$) & $2$ & $3$ & Absorbed by routine queue, pending references, or own tool work (incl.\ $2/24$ lecture and $1/2$ clinic recipients). \\
Explicit refusal of peer code & $0$ & $0$ & Zero recipients logged ``Not-Invented-Here'' distrust or refusal on principle (keyword search of logged rationales). \\
\bottomrule
\end{tabularx}
\vspace{0.2em}
{\footnotesize Panel~A counts each saved revision separately ($13$ distinct tools in $N$, $18$ in $I$). Panel~C includes one delivery between the two alumni ($N$, not reused). $^*$In arm~$N$, two test-passed tools had no live author run ($1$ passive-only tool published at period~$46$; $1$ private tool superseded before live use); restricting to tools that solved a live task for their author ($13$ in $N$, $18$ in $I$) gives $4$ passive-only, $6$ private, and $3$ direct-sent in $N$ (vs.\ $11$, $3$, and $4$ in $I$).}
\end{table}

\begin{enumerate}
    \item \textbf{Logged Rationales When Champions Built Working Tools But Did Not Send Them Directly:} Among the $18$ champion-built tools in arm~$I$ that passed own tests and solved a live task for their author ($13$ working tools in $N$), only $4$ ($3$ in $N$) were sent directly ($3$ by message and $1$ through a clinic demo in $I$). The largest group---$11/18$ ($61.1\%$; $4/13$ working tools in $N$)---were \emph{offered exclusively through passive channels} (catalogue publication, exchange listing, or both). When invoking \texttt{publish} or \texttt{join\_exchange}, champions' rationales treated posting as fulfilling sharing---for example, \emph{``publishing it within the organization makes the tested tool available for colleagues''} or \emph{``use the scheduled exchange to share the solver's limited test evidence''}---and then returned immediately to routine service inspection or further self-testing. Seven of those $11$ arm-$I$ champions ($4/4$ working passive-only tools in $N$) subsequently messaged colleagues without attaching their tool, typically sending manual answers for colleague-claimed jobs.

    \smallskip
    Only $1$ of the $11$ passive-only tools in $I$ ($0/4$ in $N$) ever received a peer message citing its identifier (at period~$47$, where the champion's reply failed on a malformed artifact ID), and only $1/11$ in $I$ (reused) and $1/4$ working passive-only tools in $N$ (retrieved at post-period~$45$ and prepared at~$46$ without live execution) were retrieved from the catalogue. Another $3$ working arm-$I$ tools ($6/13$ in $N$) were framed from inception as personal queue aids (\emph{``build a reusable, private version-lookup tool''}) and never offered anywhere, while all $4$ failed or untested drafts in $I$ ($5$ in $N$) were held back pending tests (\emph{``Keep the solver out of service use until a prepared version passes independent tests''}) and never shared in that version; all $4$ in $I$ were later revised into working tools (two additional $N$ tools passed synthetic tests without live author use, reconciling working totals with the $20$ created $N$ tools in Table~\ref{tab:v20_trace}).

    \smallskip
    By contrast, direct senders explicitly recognized passive posting's insufficiency---\emph{``The selector has been published, but there is no evidence yet that colleagues can access or choose to use it. I'm sharing it with a colleague''}---or responded to an explicit request.
    \item \textbf{What Non-Building Champions Did Instead:} Among the $39/57$ arm-$I$ champions who never wrote a Python tool ($45/57$ in $N$), all $39/39$ logged at least one case inspection in the workshop periods (as did all $45/45$ in $N$ in the same periods, where no workshop existed), and $17/39$ ($43.6\%$) achieved verified reuse of another actor's tool ($14$ alumnus tools and $3$ internal tools) versus $0/45$ ($0.0\%$) in $N$---indicating that in arm~$I$, adopting delivered alumnus tools coexisted with not authoring own-agency tools.
    \item \textbf{Logged Rationales of Direct Recipients Who Did Not Reuse:} Of the $60$ direct Python-tool delivery pairs in Study~3, $35$ ended in reuse and $25$ did not. None ($0/25$) of the non-reusing recipients logged refusal or distrust of colleague-authored code under a keyword search of logged \texttt{brief\_reason} and \texttt{memory\_note} entries (checking \texttt{distrust}, \texttt{don't/do not trust}, \texttt{prefer my own}, \texttt{not invented}, \texttt{decline/refuse to use}, and \texttt{reject the shared}) alongside the exhaustive four-category trajectory partition in Table~\ref{tab:v20_trace}C. Instead, $10/25$ ($40.0\%$) invested effort to prepare the received tool and $5/25$ passed synthetic tests on it before failing to reach a live run. 

    \smallskip
    The clearest difference between reused and non-reused pairs was \emph{delivery timing}: $18/25$ ($72.0\%$) non-reused direct pairs arrived in the final $10$ periods (post-periods $39$--$48$, median arrival period $42$) versus only $3/35$ ($8.6\%$, median period $6$) among reused pairs. Scheduled lectures, which came early, pull the reused median down, but the gap remains among the $34$ pairs delivered by ordinary message: the median arrival was period $43$ for non-reused vs.\ $34$ for reused pairs, and $18/22 = 81.8\%$ vs.\ $3/12 = 25.0\%$ arrived in post-periods $39$--$48$ (composition of the pairs in Appendix~\ref{app:reconcile}).

    \smallskip
    Late recipients explicitly hit horizon bounds (\emph{``The required format reference is pending until period 52, and the sandbox is not ready until period 51''}) or non-matching task families; the few earlier prepared recipients who never ran the tool live encountered colleague-claimed cases, rotating references, or unresolved edge-case caution (\emph{``the solver's tie behavior remains unspecified, so I'm asking the manager for the applicable rule before relying on or revising it''}).
\end{enumerate}

\section{What This Kind of Experiment Can and Cannot Ask}
\label{sec:scope}

Our second claim is that the limits of such experiments follow from how the support package is composed, what is counted, and how starting conditions are set. Six conditions bound what Studies~1--3 can say.
\begin{enumerate}
    \item \textbf{Capability floor (starting condition):} Pretrained \texttt{gpt-6-luna} personas passed $95.8\%$ of baseline coding and verification probes ($97.5\%$ overall), even when prompted as novices. We did not design this floor; the probes revealed it, and it bounds the experiment in two ways. As a limit, classroom sessions cannot measure human instructional skill gain, and gaps in civil servants' AI training and experience (in one survey, $59.4\%$ of responding officials had received no AI-tool training \cite{v09survey2025}) lie outside the model. As a scope, the model studies diffusion where basic coding is not the bottleneck, so simulated $I-N$ differences reflect access, coordination, and resource allocation. In Szulanski's terms, the floor largely removes the barrier he found largest, the recipient's absorptive capacity \cite{szulanski1996}; what remains corresponds to his relationship and context barriers.

    \smallskip
    AI assistance may be moving real offices toward that condition: among $244$ attendees of a ministry briefing on the ``AI Government Lab'' for officials' direct development, the main reported barriers were a lack of development environments and subscriptions ($68\%$), applying security guidance ($59\%$), and data linkage ($40\%$) \cite{mois2026}, and a ministry release presents direct development as open to officials who cannot code \cite{mois2026apr}. That sample is self-selected, and obtaining code with assistance is not the same as verifying it. Other evidence points the other way: in a pre-survey by the Korea Institute of Public Administration of $62$ central officials attending a Grade-5 promotion course and $160$ officials in three local governments, lack of AI knowledge or skills was the second most frequent category of coded open-ended responses ($20$ of $93$ responses from central officials, $21.5\%$; $30$ of $120$ from local officials, $25.0\%$) \cite{kipa2026barriers}. We therefore do not claim that the floor holds for civil servants in general.
    \item \textbf{Workload regimes and supplier queues (starting condition):} At slack load, manual work cleared nearly all arrivals, capping throughput (Study~1); under overload, queues grew without relief as an upper-bound stress test (Study~2). Study~3 calibrated clerical overtime and applied it symmetrically to external alumni. Descriptively, alumnus-authored reuse in $N$ was $0$ events in Study~3 against $34$ in Study~2, and alumni joined $4.2\%$ of exchange opportunities; because workload, alumni queues, and the package changed together, and the first generation had no exchanges, neither figure isolates the effect of giving alumni a queue. Whether potential tool suppliers carry their own operational queue is a starting condition that such models should state explicitly.
    \item \textbf{Pathway latency and smoke firewalls (what is counted, and when):} Endogenous reuse required a multi-period chain (median $15$ periods to first delivery plus median $5$ to first reuse in Study~1), rendering $24$-period horizons and $6$--$8$-period smoke runs blind to downstream adoption (Appendix~\ref{app:history}). In Study~3 the $10$-period smoke block and the stage-one check were read for mechanical and execution facts only, and no design element was changed after either.
    \item \textbf{Package composition, metadata venues, and action-allowlist leakage:} Both confirmatory studies test bundled interventions ($I$), precluding single-instrument attribution, and neither models protected diffusion time or sharing incentives (Table~\ref{tab:mapping}). Study~3 adds two descriptive observations about package composition, neither of which separates components: (a) no non-champion colleague in another agency reused a champion-built tool (the only such cross-agency use was $4$ runs by another agency's champion in one block) in an arm whose cross-agency venue (\texttt{C3}) exchanged \emph{descriptions and contacts} rather than code, while the significant rise in cross-agency reuse ($p=0.0039$), a count that treats the alumni's organizations as separate agencies, came, in the post-hoc trace, almost entirely from alumnus tools attached to scheduled guest lectures---a channel inherited from the first-generation package rather than introduced in Study~3, so it cannot be credited to the new components; and (b) an aggregate execution check ($58.1\%$ workshop spend $\ge 50\%$) passed even though $66.2\%$ of spent \texttt{workshop\_effort} went to $1$-unit \texttt{inspect} calls on own-agency cases and $1.5\%$ to $2$-unit \texttt{write\_artifact} actions, so an allowlist that admits an everyday action can satisfy a spend threshold without the intended activity (\emph{action-allowlist leakage}).
    \item \textbf{Zero-inflated discrete power and baseline drift:} With $7$--$8$ blocks (Study~2), exact sign-flip tests detect only large continuous shifts ($d_z \ge 1.18$--$1.31$), and once Study~2 fell to $7$ blocks the minimum attainable two-sided $p$ ($0.0156$) exceeded the first Holm threshold ($0.0125$), so its secondary contrasts could not be rejected by any data. Study~3 was planned at $20$ blocks for $0.811$ conditional reference power under $+\lambda = 1.0$ and completed $19$; with the primary endpoint narrowed to champion-built tools under overtime-level load and working alumni, the baseline was $0.105$ and $14/19$ blocks were tied---leaving only $5$ informative blocks ($<6$ required for two-sided $p \le 0.05$). Power projections anchored to a prior generation's baseline break when starting conditions or authorship rules change.
    \item \textbf{Execution determinism and reasoning token caps:} Running at most $4$ blocks at once, both Study~2 ($7/7$ strict replay) and Study~3 ($19/19$) recorded no sandbox timeout, and no Study~3 block halted on the $90{,}000$-character observation bound. In the first four Study~3 blocks the longest observation was $77{,}459$ characters and selective trimming was never triggered; trimming counts for the other $15$ blocks were not tabulated, so we do not claim that trimming prevented a halt. The one interrupted Study~3 block shows a different limit: variable internal reasoning can use up the output-token cap mid-run, so the rule for excluding such blocks has to be fixed before unblinding.
\end{enumerate}
These boundaries are properties of simulation design choices, not of the human policy. Appendix~\ref{app:checklist} distills them into pre-execution checks.

\section{Field Implications and Survey Indicators}
\label{sec:field}

Across all three workload regimes, in exploratory and post-hoc decompositions, simulated cross-author reuse tracked direct artifact handover rather than passive repository discovery or metadata-only networking: in the $48$-period version of Study~1, all $16$ societies with reuse had a direct delivery ($16/24$ societies with a delivery vs.\ $0/18$ without); in Study~2 under overload, $44/49$ reusers ($89.8\%$) had received a tool by message; and in Study~3, tools handed over directly were mostly used ($8/8$ alumnus tools attached to guest lectures; $4/6$ champion-sent pairs), while no non-champion colleague in another agency reused a champion-built tool in an arm whose cross-agency venue exchanged descriptions and contacts only. Catalogue discovery was uncommon but not absent: $5/49$ reusers in Study~2 and $2$ of the $5$ colleagues who reused a champion-built tool in Study~3 found it there.

An auxiliary review of a public archive of Korean public-sector AI cases (PAX; $8$ purposively sampled records across $7$ case groups out of $654$ records \cite{pax}) likewise found case summaries describing packaging friction and interactive issue-response loops rather than passive code uploads; the archive is a voluntary-sharing sample whose published records are AI-rewritten summaries of the original posts, and it was not used for calibration.

Two studies of LLM agent societies report the opposite pattern, and the difference in design bounds our result. In SwarmWorld roughly $95\%$ of first adoptions began with physical observation, and direct inventor-to-adopter contact was not consistently enriched \cite{swarmworld}; there, however, adoption includes merely observing an artifact, and nearby artifacts enter each agent's observation automatically. AgentRxiv's gains rest on a required retrieval step \cite{agentrxiv}, and Jha et al.\ find that agents copy peers readily when copying is a cheap, visible action \cite{recursivesocial}. In \study{} an agent must choose to search a catalogue, prepare a sandbox, and execute a tool fitted to another agency's context. The rarity of repository-driven reuse here may therefore depend on how costly and how salient that pull action is, not on a reluctance to reuse.

\begin{figure}[!htbp]
\centering
\includegraphics[width=\linewidth]{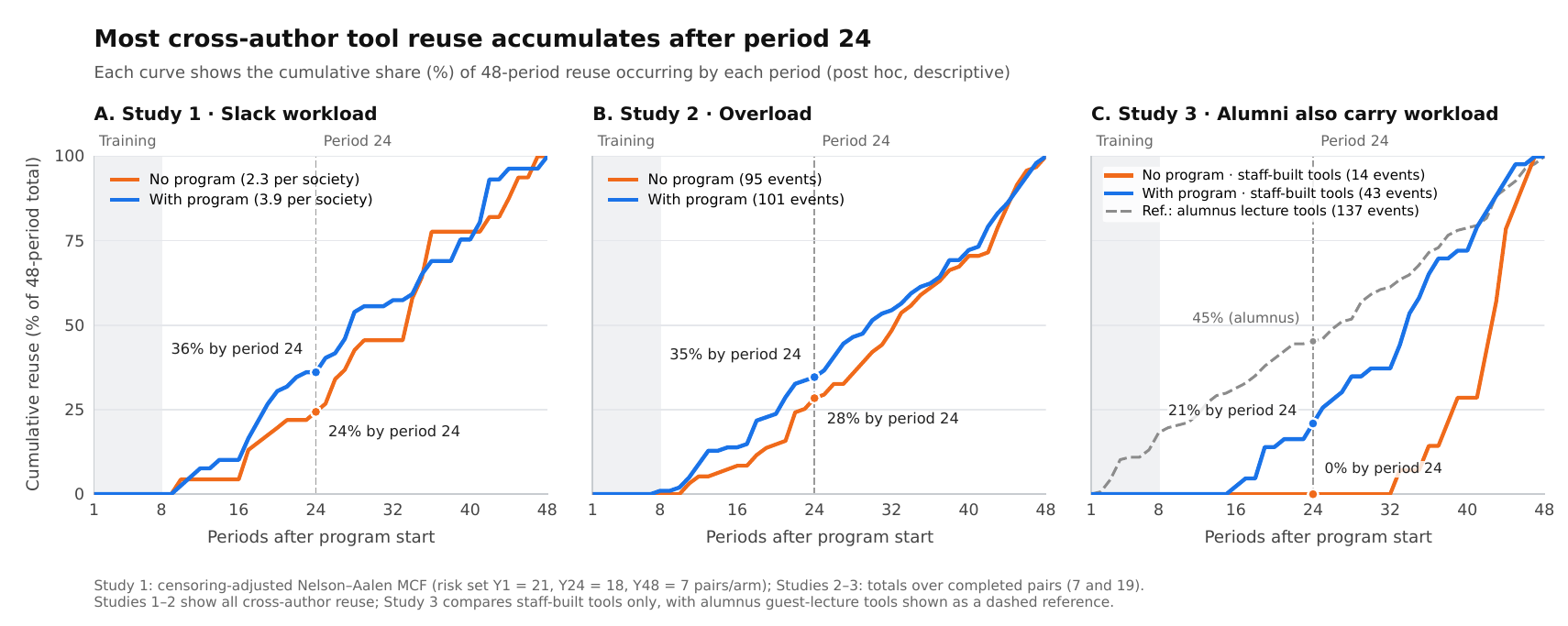}
\caption{Normalized period-by-period cumulative verified cross-author Python reuse curves ($\%$ of each curve's $48$-period total) comparing No-Program ($N$, orange) and With-Program ($I$, blue) across all three studies (post hoc, descriptive); absolute $48$-period volumes appear in each legend. Shaded bands mark the period $1$--$8$ training/support window; vertical dashed lines mark period~$24$ with inline cumulative shares rounded to the nearest integer. \textbf{A:} Study~1 (\texttt{v0.12}, slack $L_0 = 0.5$, all cross-author reuse): Nelson--Aalen mean cumulative function $\hat{\Lambda}(t)=\sum_{s \le t} d_s/Y_s$ over $21$ right-censored pairs ($Y_1=21, Y_{24}=18, Y_{48}=7$ pairs/arm; $N$: $24.4\%$ by period~$24$, $0.56 \to 2.29$/soc.; $I$: $36.1\%$, $1.42 \to 3.93$/soc.; $58.1\%$ of raw events after period~$24$; assumes non-informative censoring across variants $A$--$E$; read for temporal shape only, as the $7$ uncensored pairs reversed sign). \textbf{B:} Study~2 (\texttt{v0.16}, overload $L_2 = 1.5$, $7$ completed pairs, all cross-author reuse): near zero at period~$8$ ($0$ vs.\ $1$ event, or $0.14$/soc.), with $28.4\%$ ($N$, $95$ events) and $34.7\%$ ($I$, $101$ events) by period~$24$ ($68.4\%$, $134/196$, after period~$24$). \textbf{C:} Study~3 (\texttt{v2.0}, calibrated $L_1 = 1.125$, $19$ completed pairs): isolates internally authored (staff-built) tools ($N$: $0.0\%$ by period~$24$, $14$ events; $I$: $20.9\%$, $43$ events, $79.1\%$ after period~$24$) against the grey dashed reference of pre-built alumnus tools delivered during scheduled guest lectures ($45.3\%$ by period~$24$, $137$ events).}
\label{fig:cumdiff}
\end{figure}

Comparing the two model generations sharpens what field research must separate. Even after Study~3 equipped champions with an own-tool workshop, a hub-leader label, and standing exchanges while giving alumni realistic queues, $76.1\%$ ($137/180$) of arm-$I$ reuse events still came from alumnus-built tools, whereas, in the post-hoc trace, champion-built tool spread thinned out upstream at building ($18/57$ champions) and direct colleague sending ($4$ pairs by message across $19$ blocks, plus $2$ by clinic demo). We fix four simulation-derived propositions---hypotheses for empirical testing, not estimates of human behavior---before collecting field data:
\begin{itemize}
    \item \textbf{Field Proposition 1 (Direct Contextual Handover Over Portals and Showcases):} Colleague reuse will predominantly follow direct 1:1 or small-cohort handover of executable tools adapted to the recipient's data formats (after concrete case exposure or structured workshops/lectures), whereas passive repositories and showcase events that exchange only descriptions or contacts will rarely yield cross-unit reuse on their own. In Study~3 the one rejected secondary contrast ran, descriptively, through alumni attaching tools to scheduled guest lectures, a channel that the lecture instruction partly prompts; whether graduates' lectures carry tools in the field is a question to measure, not a result. Study~3's $8$ lecture tools had been tested only on the alumnus's own organization before delivery, so the clause on adaptation to the recipient's data formats rests on Study~1, where most delivered tools had been tested on the recipient's agency but the $7$ recipients of tools tested elsewhere also reused; it is the weakest part of this proposition. A ministry release describes a comparable case in the field: certified champions in one city held sessions to teach colleagues to build their own work programs with AI, and an AI and data policy study group they started voluntarily has grown to $7$ teams and $32$ people \cite{mois2026may}. It is a single case selected by the ministry.
    \item \textbf{Field Proposition 2 (Upstream Authoring and Handover Bottlenecks):} The spread of champion-built tools will be limited less by colleagues declining delivered tools than by two upstream steps: few graduates completing a reusable own-agency tool, and few of those tools being handed directly to a colleague. This proposition rests on Study~3's post-hoc funnel and trace audit, not on the primary test of colleague reuse of champion-built tools, which is inconclusive. In arm $I$, $18/57$ champions built a tool, $11/18$ working tools stopped at catalogue or exchange listings, and only $6$ tool--recipient pairs received one directly. Champions meanwhile left $17.3\%$ ($N$) and $18.7\%$ ($I$, excluding expired workshop units) of their effort unspent, and $0/25$ recipients who left a tool unused logged a refusal (Section~\ref{sec:v20_trace}). Study~3 did not test protected diffusion time, coaching mandates, or incentives, so it cannot say whether any of them would change these steps.

    \smallskip
    The official scaling plan already gives Black-certified champions extra credit in a fast-promotion review and announces further incentives, such as special performance awards, for high performers \cite{mois2026}; measures of that kind address the steps named here and were outside our model. Two official records are consistent with the proposition without measuring it. In October 2026 the ministry described most of the projects registered in its shared repository as still individual experiments \cite{mois2026oct}. At a meeting with the Prime Minister attended by $16$ invited AI champions and officials recognized for AI use, participants said that they work on AI tools in their own time and at their own expense, that such efforts receive no incentives or other rewards, and that when a tool they built fails, responsibility falls on the developer alone \cite{opc2026}; this is the testimony of a selected group, not a survey.

    \smallskip
    Field measurement must separate whether diffusion stalls because graduates do not complete reusable own-agency tools during training, treat portal uploads or showcase talks as sufficient sharing, lack protected post-course time, or refrain from proactive handover without explicit peer requests; the healthcare implementation literature likewise notes that few studies have tried to explain the mechanisms by which champions influence implementation, and reports that a single champion per site was often not enough where many people had to change their behavior \cite{miech2018}; our design nominates one champion per agency.
    \item \textbf{Field Proposition 3 (Training Deductions and Supplier Queue Crowding):} In the simulation, where no workload relief or backfill was modeled, effort deducted for training or spent on exchanges was not recovered within the horizon in most blocks (Study~2: $5/7$ blocks; Study~3: $14/19$ blocks, descriptive), and alumni carrying full agency workloads rarely joined voluntary cross-agency venues ($4.2\%$ in Study~3) outside scheduled duties. Whether real cohorts receive such relief, and how quickly real training pays back, are questions for field measurement. The simulated agents gain no skill from training, so the model counts the time cost of training but not its main intended benefit.
    \item \textbf{Field Proposition 4 (Evaluation Horizon):} Peer reuse counted at or shortly after course completion will understate eventual diffusion, and an early zero should not be read as failure. Figure~\ref{fig:cumdiff} plots period-by-period normalized cumulative cross-author reuse curves ($\%$ of $48$-period total) comparing $N$ and $I$ across all three studies (post hoc, descriptive).

    \smallskip
    Endogenous internal diffusion was near zero through the support window (post-periods $1$--$8$) and emerged predominantly in the second half of the $48$-period horizon: 
    \begin{itemize}
        \item \emph{Study~1:} first delivery came at a median of post-period $15$ and first reuse a median of $5$ periods after delivery; $54/93$ ($58.1\%$) events came after period $24$. Adjusted for pairs cut off by credit exhaustion, $24.4\%$ ($N$) and $36.1\%$ ($I$) of the $48$-period total had occurred by period~$24$. The pooled $I > N$ gap at period~$48$ reflects late arm-$I$ reuse in pairs halted during periods $25$--$47$, and the $7$ complete pairs had $N > I$, so the curve shows timing and not a difference between arms.
        \item \emph{Study~2:} $0$ ($N$) and $1$ ($I$) reuse events occurred by period $8$, and $134/196$ ($68.4\%$; $71.6\%$ in $N$, $65.3\%$ in $I$) after period $24$.
        \item \emph{Study~3:} all events in $N$ ($14/14$) and $34/43$ ($79.1\%$) events with staff-built tools in $I$ came after period $24$. The early rise in $I$ came only from pre-built alumnus tools delivered at guest lectures.
    \end{itemize}

    \smallskip
    Consistent with this lag, $18/25$ ($72.0\%$) non-reused direct deliveries in Study~3 arrived in the final $10$ periods (Section~\ref{sec:v20_trace}), and our own $6$--$8$-period smoke readings misled us on two designs for the same reason (Appendix~\ref{app:history}). The time cost of training, by contrast, falls in the first periods, so an early assessment sees the cost before endogenous diffusion can appear. Repenning and Sterman describe a comparable worse-before-better pattern for process improvement, and managers abandoning a method because early performance does not improve \cite{repenning2001}; in their account the later gain comes from growing capability, which our agents lack, so the parallel covers only the timing of costs.

    \smallskip
    Simulated periods are not calibrated to calendar time: the proposition concerns ordering and relative lag, not a number of months. The matching field indicator is the time from course end to first peer reuse (Table~\ref{tab:field}), recalled by respondents and reported by time since completion, so that a recent graduate's zero is read as not yet observed.
\end{itemize}

Table~\ref{tab:field} maps each simulated stall point to a field indicator and survey domain. Fixing these propositions and indicators in this preprint precedes data collection. The planned survey of real AI champions (target $n=100$; anonymous and voluntary, collecting no personally identifying or sensitive information) has no non-participant control group and cannot identify causal policy effects; it tests where reported human diffusion stalls along the same funnel. Only champions respond: reuse by colleagues is the champion's report, and responses are neither linked to colleagues nor followed over time. Because a producer readily observes direct 1:1 handover while silent downloads from a portal can go unseen, channel and adaptation items will capture both the champion's outbound reports (distinguishing confirmed reuse and the basis of that knowledge from portal uploads with unknown uptake) and the champion's \emph{own inbound reuse} of peer or alumnus tools (avoiding producer visibility bias); own-tool creation items will separate technical coding/debugging difficulty from routine work intrusion to test the simulation's capability-floor scope condition; time-to-first-reuse across graduation vintages will use right-censored survival summaries stratified by cohort/tier, alongside items on tools both left behind and inherited across personnel rotation; and italicized external records (\emph{portal logs}, \emph{admin records}, \emph{rotation and handover records}) will serve strictly as aggregate institutional checks rather than record-linked individual covariates.

\begin{table}[!htbp]
\centering
\caption{From simulated stall points to field indicators across Studies~1--3. Evidence status: exploratory (Study~1), confirmatory/inconclusive/descriptive (Studies~2--3), post hoc, or not modeled. Sources in italics are existing records outside the anonymous champion survey.}
\label{tab:field}
\footnotesize
\setlength{\tabcolsep}{4pt}
\begin{tabularx}{\linewidth}{@{}lYYY@{}}
\toprule
Stage & Simulation Evidence (Status) & Field Indicator & Survey Domain / Source \\
\midrule
Own-tool creation & $18/57$ $I$ champions built a tool; $5/331$ workshop units on \texttt{write\_artifact} (Study~3, post hoc). & Completion of a working own-agency tool during the $160$-h course vs.\ routine work intrusion and coding/debugging difficulty. & Course project completion; technical skill barriers; post-return usability of PoC. \\
Problem exposure & $14/17$ $N$-arm staff recipients first granted case access (Study~1, exploratory); $0/6$ reused champion deliveries in $I$ were recipient-requested ($1/2$ in $N$; Study~3, descriptive). & Whether peer reuse begins from a colleague's concrete case request vs.\ unsolicited champion push. & Help requests: initiator, frequency, case sharing. \\
Handover channel & $0/18$ without delivery vs.\ $16/24$ with (Study~1); $44/49$ via message (Study~2, post hoc); $8/8$ lecture tools \& $4/6$ sent pairs reused; no non-champion in another agency reused a champion tool (Study~3, post hoc). & Share of reused tools obtained via direct file/code handover vs.\ portal search or showcase events (both outbound reports and respondent's own inbound reuse). & Outbound/inbound sharing channels; exchange follow-up; \emph{portal logs} (aggregate). \\
Local fit \& adaptation & $54/61$ recipients got locally tested tools, but all $7$ others also reused (Study~1, exploratory); $0/77$ $I$ tools revised by others (Study~3, post hoc). & Extent of schema/format adaptation performed when adopting others' tools or assisting colleagues during handover. & Inbound/assisted adaptation effort; code modification vs.\ as-is use. \\
Setup readiness & Readiness-cue variants $D, E$: $60/93$ reuse events (Study~1, exploratory). & Delays and approvals for intranet Python/LLM execution and data access. & Sandbox/security review lead times. \\
Direction of cross-unit reuse & $S_3$ cross-org events $0 \to 7.42$/soc.\ ($0 \to 141$ total, $p=0.0039$, confirmatory), of which $134/141$ were alumnus$\to$champion runs (post hoc); $P_1$ \texttt{E1\_self} $0.105 \to 0.263$ ($p=0.688$, inconclusive; $0$ cross-org). & Colleagues in own vs.\ other agencies reusing a champion's self-built vs.\ relayed tool; alumnus engagement ($4.2\%$ exchange rate). & Intra- vs.\ inter-agency reuse as reported by the champion, with the basis of that knowledge; respondent's own reuse of others' tools; alumni workload. \\
Time vs.\ backlog & Unrecovered by p48 in $5/7$ blocks (Study~2) and $14/19$ blocks (Study~3, descriptive); $17.3\%$ ($N$) vs.\ $20.9\%$ ($I$; $18.7\%$ ex-workshop) of total champion effort unspent (post hoc). & Backlog/overtime during and after training; presence of official workload relief or protected relay hours. & Time burden; institutional relief/incentives; \emph{admin records} (aggregate). \\
Latency \& continuity & Median delivery p$15$, lag $5$ periods (Study~1); staff rotation not modeled. & Months from course end to first peer reuse (stratified by cohort/tier); tools left behind and inherited after rotation. & Right-censored recall window; \emph{rotation and handover records} (aggregate). \\
\bottomrule
\end{tabularx}
\end{table}

\FloatBarrier
\section{Limitations}
\label{sec:limitations}
This research program has clear limitations that bound its interpretation:
\begin{itemize}
    \item \textbf{Not a Program Evaluation:} The studies use no data on how the MOIS program is run or what it achieves. The simulated packages are stylizations built from published documents and, for the alumnus lectures, one author's observation. Because the agents gain no skill from training, the model registers the time cost of training but not its main intended benefit. Nothing here measures whether the real program is effective or well run.
    \item \textbf{Model, Prompt, and Service-Tier Specificity:} All runs used a single frontier reasoning model (\texttt{gpt-6-luna}, medium reasoning effort, structured JSON schemas; standard tier in Studies~1--2, \texttt{flex} tier in Study~3). Other model families, reasoning budgets, or open-ended coding interfaces may exhibit different rates of tool authoring, repository search, self-preference \cite{panickssery2024}, or compliance with role text (in Study~3 arm~$I$, all $6$ reused champion deliveries were unsolicited). Because we honored Study~3's pre-committed hard stop before field work, we did not run cross-model replications, paraphrase-robustness checks of agent-facing wording, or the unawareness probe of J.~Zhou et al.\ \cite{pimmur}; prompt-delivered interventions such as the hub-leader role can produce both missed and spurious effects \cite{litao}, and the guest-lecture slot partly prompts tool attachment through its instruction. We therefore frame the single-model results strictly as a scope-bounded hypothesis generator---isolating coordination and handover bottlenecks where basic coding is not limiting---whose external validity to human civil servants must be tested empirically via the pre-fixed survey indicators in Section~\ref{sec:field} rather than inferred from model behavior alone.
    \item \textbf{Bundled Interventions, Action-Allowlist Leakage, and Non-Causal Cross-Generation Contrast:} Neither confirmatory study isolates individual policy instruments within arm~$I$, and neither models protected diffusion time or sharing incentives (Table~\ref{tab:mapping}). In Study~3, \texttt{inspect} on own-agency cases was allowed inside \texttt{workshop\_effort} and took $66.2\%$ of spent workshop units, the $8$-period exchange cadence was an uncalibrated assumption, the execution-check thresholds were set without an empirical basis, the agent-facing wording was approved by the principal investigator without independent review, and the rise in cross-agency reuse ran mostly through guest lectures inherited from the first-generation package; first- versus second-generation differences shift workload, alumni queues, and treatments simultaneously (precluding cross-generation causal attribution). Although Study~3's primary measure (colleague reuse of champion-built tools) misses peer-modified copies, post-hoc auditing confirmed $0$ cross-actor revisions.
    \item \textbf{Discrete Power Floors and Interrupted Trajectories:} The $48$-period version of Study~1 halted at $21/40$ pairs on credit exhaustion, making its funnel observational. Study~2 completed $7/8$ blocks and Study~3 $19/20$; the two interrupted blocks are described in Sections~\ref{sec:study2} and~\ref{sec:study3}. Even with $19$ blocks, $14$ ties at zero on the primary test left only $5$ informative blocks.
    \item \textbf{Non-Equivalence to Human Public Officials:} Korean administrative assessments, surveys, recruitment notices, and overtime statistics grounded structural rules, but effort costs, delays, and tasks remain stylized abstractions. Whether human AI champions stall at own-tool completion, protected time, or interpersonal handover must be answered empirically via Section~\ref{sec:field}. The agents' uniform coding and verification ability matches, at most, offices where AI assistance has already made basic coding easy; where it has not, the skill effects of training that the model omits may matter most.
\end{itemize}

\section{Conclusion}
\label{sec:conclusion}
We asked where diffusion succeeds or stalls between a trained employee's tool and a colleague's verified use of it when basic coding is not the bottleneck. In these simulated organizations, tools that were handed over directly were often used, but most champions built no tool, and most working champion tools in the program arm were only listed, not sent. This pattern comes from exploratory and post-hoc evidence. The two prespecified tests did not show that the program package raised throughput or colleague reuse of champion-built tools; those results are inconclusive. The one rejected contrast, cross-agency reuse, ran descriptively almost entirely through alumnus tools delivered at guest lectures rather than through the components added in Study~3.

These results describe one language model in a stylized environment and do not evaluate the real program. Their use is to say what to measure: whether tools are handed over directly, whether graduates complete a reusable tool, whether training time is recovered, and how long after a course reuse is counted. The six design conditions state what experiments of this kind must settle before their results can be read, and the four field propositions, fixed before data collection, can now be tested with human champions.

\section*{Use of Generative AI}
Apart from the simulated agents, which are the object of study, generative AI coding assistants (Anthropic's Claude Code, OpenAI's Codex, and Google's Antigravity) were used throughout this project: to draft the experimental designs and protocols; to write and test the simulation, transport, and analysis code; to review designs and code, including the separate design review of \texttt{v0.15} reported in Appendix~\ref{app:history}; to run the frozen analysis scripts and the post-hoc log audits; to check the references against their sources; and to draft and edit the text, tables, and figures of this manuscript. W.K. and J.P. set the research questions, chose among and approved the drafted designs, and approved each protocol freeze and each paid run. All authors are responsible for the content of the paper. No AI system is listed as an author.

\section*{Author Contributions}
W.K. conceived the project, designed and implemented the simulations, ran the analyses, and drafted the manuscript. J.P. reframed the research questions and the stage-wise measurement plan, reviewed the literature, reviewed the study designs and the policy interpretation of the results, verified the government sources, and wrote the public-sector literature review and the contributions statement. H.S. reviewed the manuscript and provided comments. All authors approved the final manuscript. This work used the AI assistance described above.

\section*{Competing Interests}
W.K. took part in the 2026 course of the AI Champion program as a trainee. The authors declare no other competing interests.

\section*{Funding}
This research received no external funding. W.K. and J.P. paid the API costs themselves.

\section*{Disclaimer}
The views expressed are those of the authors and do not represent the positions of their affiliated institutions, their employers, or any government agency.

\section*{Data and Code Availability}
All simulation engines (\nolinkurl{ai_champ_mas/}, \nolinkurl{ai_champ_mas_v13/}, \nolinkurl{ai_champ_mas_v16/}, \nolinkurl{ai_champ_mas_v20/}), prompts, configurations, SHA-256 frozen protocols (\nolinkurl{research/v16_frozen_protocol_2026-11-25.json}, \nolinkurl{research/v20_frozen_protocol_2026-11-26.json}), execution and analysis records (\nolinkurl{research/v20_run_record_2026-11-28.json}, \nolinkurl{research/v20_analysis_record_2026-11-28.json}), prespecified outputs (\nolinkurl{research/v16_results.json}, \nolinkurl{research/v20_results.json}), post-hoc pathway, context, trace, and trajectory audits (\nolinkurl{research/v12_context_audit_2026-11-30.json}, \nolinkurl{research/v12_context_audit_full_2026-12-23.json}, \nolinkurl{research/v20_tool_revisions_2026-12-24.json}, \nolinkurl{research/v20_champion_reuse_routes_2026-12-24.json}, \nolinkurl{research/v16_pathway_and_sensitivity_2026-11-26.json}, \nolinkurl{research/v20_posthoc_funnel_2026-11-28.json}, \nolinkurl{research/v20_posthoc_trace_audit_2026-12-01.json}, \nolinkurl{research/diffusion_trajectories_2026-12-01.json}), design drafts (\nolinkurl{research/v17_hub_leader_design_draft_2026-11-26.md}, \nolinkurl{research/v20_self_built_champion_design_draft_2026-11-26.md}), and the read-only audit, asset, and verification scripts (\nolinkurl{scripts/posthoc_v12_context_audit_full.py}, \nolinkurl{scripts/posthoc_v20_tool_revisions.py}, \nolinkurl{scripts/posthoc_v20_champion_reuse_routes.py}, \nolinkurl{scripts/posthoc_v20_trace_audit.py}, \nolinkurl{scripts/posthoc_diffusion_trajectories.py}, \nolinkurl{paper/build_manuscript_assets.py}, \nolinkurl{paper/manuscript_metrics.json}, \nolinkurl{scripts/check_manuscript_numbers.py}) are archived in the companion repository (\url{https://github.com/amnotyoung/capable-agents-sticky-tools}) without post-hoc modification of any frozen file. Executing live simulations or re-running bit-exact saved-response replay requires macOS because isolated Python tool execution relies on \nolinkurl{/usr/bin/sandbox-exec} (Seatbelt); all frozen-data analysis, post-hoc audit, number-verification, and figure-reproduction scripts run cross-platform in standard Python without API calls. Multi-gigabyte per-run \nolinkurl{runs/} directories (raw event logs and saved API responses required to re-execute bit-exact saved-response replay from scratch) are omitted from the lightweight Git repository and preserved by the authors (available upon reasonable request).

\appendix

\section{Protocol History: \texttt{v0.13}--\texttt{v0.15}}
\label{app:history}

After \texttt{v0.12} halted on credit exhaustion, we sought a cleaner confirmatory test before resuming paid runs. That effort produced three fully implemented, hash-frozen protocols---\texttt{v0.13}, \texttt{v0.14}, and \texttt{v0.15}---each accompanied by power simulations and a single excluded paid smoke block (totaling USD $3.29$; Table~\ref{tab:pitfalls}). None was run past its smoke block. \texttt{v0.13} and \texttt{v0.14} were held on the judgments listed in the table, and a separate design review of \texttt{v0.15} recommended against running it as frozen. The remaining flaws in the table come from our own later audit of the three designs, made while drafting this manuscript; that review of \texttt{v0.15} did not read the \texttt{v0.13} code. The frozen cost estimates of the three full runs ranged from about USD $115$ to USD $240$. We report this history so that the analysis path is fully visible; it informs Section~\ref{sec:scope} and Appendix~\ref{app:checklist} but is not a separate result.

\begin{table}[!htbp]
\centering
\caption{Audit of post-\texttt{v0.12} prespecified protocols, excluded smoke checks, and diagnosed design vulnerabilities.}
\label{tab:pitfalls}
\footnotesize
\setlength{\tabcolsep}{4pt}
\begin{tabularx}{\linewidth}{@{}l>{\hsize=0.9\hsize}Yr>{\hsize=0.5\hsize}Y>{\hsize=1.0\hsize}Y>{\hsize=1.6\hsize}Y@{}}
\toprule
Protocol & Prespecified Contrast & Smoke (USD) & Smoke Reuse & Reason Held at the Time & Structural Flaw Identified in Audit \\
\midrule
\texttt{v0.13} & Arm $N$ (cell $A$): $C$ vs.\ $M$ (contact) vs.\ $T$ (cold tool injection at p4), $24$ blocks, $28$p & $6$p (\$0.98) & $0$ ($3$p post-inject) & Judged baseline workload ($0.5$) unrealistic after $0/3$ recipients used tool in $3$ periods. & Cold \texttt{external0}-tested injection mismatches \texttt{v0.12} contextual pull-push ($0/61$); mutates \texttt{mentor-0} state/contacts; cell $A$ lacks readiness cues; simulated power drops to $0.07$--$0.42$ if $p_T \le 15\%$. \\
\texttt{v0.14} & Arm $N$: demand/capacity $L_0(0.5)$ vs.\ $L_1(1.125)$ vs.\ $L_2(1.5)$, $16$ blocks, $48$p & $8$p (\$1.33) & $0$ across $L_0,L_1,L_2$ & Backlog grew ($9, 65, 109$ jobs) while $L_2$ still left $28\%$ effort unused; judged backlog inconsequential. & $8$-period smoke could not observe reuse (median lag $5$p after median delivery $15$p); program treatment $I$ dropped entirely (goal drift). \\
\texttt{v0.15} & Arm $N$ at $L_2$: no accountability ($L_2N$) vs.\ statutory delay notices \& evaluation ($L_2A$), $32$ blocks, $48$p & $8$p (\$0.98) & $0$ in $L_2N, L_2A$ & Held for independent review before full matrix (USD $160$--$240$). & Accountability applies only to staff while reuse requires alumnus supply (unreached by treatment); FIFO perverse incentive ($1.0$ on-time vs.\ $0.5$ late favors abandoning backlog); statutory mis-mapping of exemption clause. \\
\bottomrule
\end{tabularx}
\end{table}

\begin{figure}[!tbp]
\centering
\includegraphics[width=\linewidth]{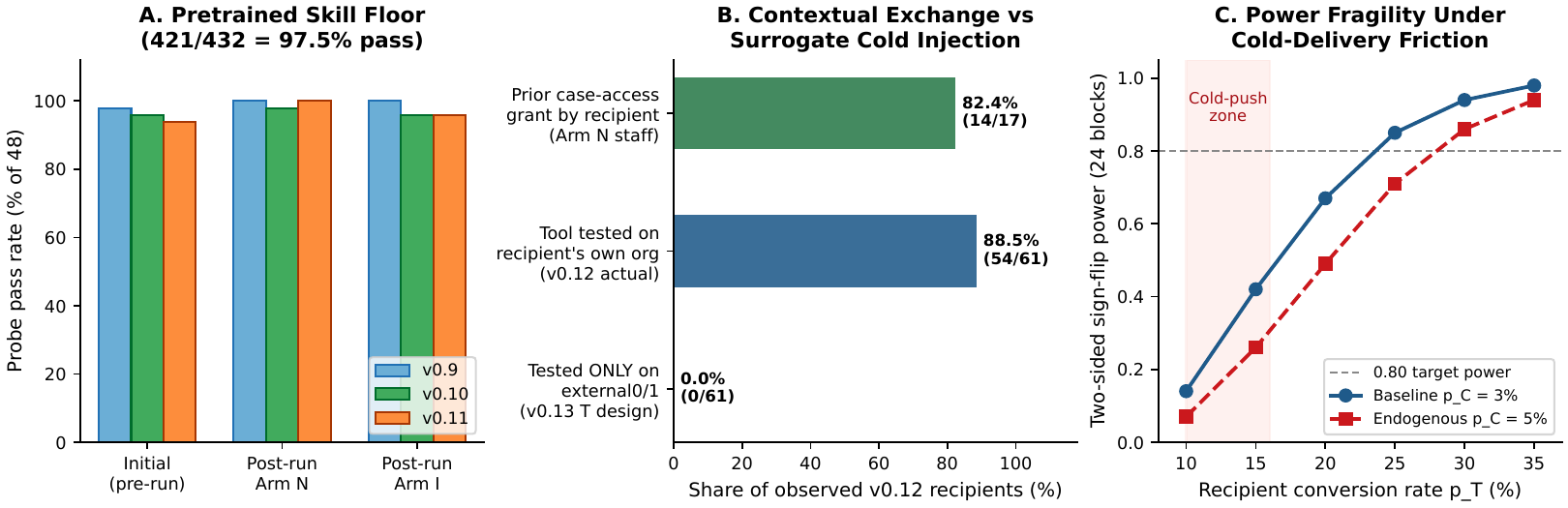}
\caption{Design diagnostics from the protocol history. \textbf{A:} Isolated capability probes across \texttt{v0.9}--\texttt{v0.11} ($48$ checks per bar; $432$ total) saturate near $100\%$ regardless of novice persona prompts or program participation. \textbf{B:} Audit of all $42$ \texttt{v0.12} event logs ($61$ recipients) shows endogenous delivery usually followed recipient access grants and tests on the recipient's own agency, whereas \texttt{v0.13}'s cold injection supplied \texttt{external0}-only test metadata ($0\%$ precedent). \textbf{C:} Simulated power of the two-sided sign-flip test for \texttt{v0.13} ($24$ blocks, $k=3$ recipients, $\mathrm{ICC}=0.3$; $20{,}000$ replicates per point, recomputed for this manuscript with \texttt{scripts/posthoc\_v13\_power\_recheck.py}) is $0.85$ at the planned $25\%$ conversion with $3\%$ control reuse, and falls to $0.42$ at $15\%$ conversion and to $0.26$ if control reuse is also $5\%$.}
\label{fig:pitfalls}
\end{figure}

\subsection{Short Smoke Tests and Goal Drift}
To avoid wasting API budget on broken configurations, it is standard engineering practice to run a short live smoke test ($6$--$8$ periods) before launching a $48$-period matrix. In \texttt{v0.13} and \texttt{v0.14}, however, reading behavioral counts from short smoke runs contributed to two premature redesigns (Table~\ref{tab:pitfalls}):
\begin{itemize}
    \item In \texttt{v0.13}, $0/3$ recipients requested a sandbox within $3$ periods after period-$4$ injection; this was read as ``lack of workload pressure,'' prompting \texttt{v0.14}.
    \item In \texttt{v0.14}, an $8$-period smoke showed rising queues ($9, 65, 109$ open jobs across $L_0, L_1, L_2$) with $0$ employee tool reuse and $28\%$ unused effort in $L_2$; this was read as ``lack of accountability,'' prompting \texttt{v0.15}.
    \item Yet \texttt{v0.12} data already showed that $0$ tool reuse by period $6$--$8$ is the \emph{normal baseline trajectory} even in societies that eventually reuse heavily after period $24$ (Figure~\ref{fig:funnel}B).
\end{itemize}
Chasing behavioral realism in the environment also caused \textbf{goal drift}: both \texttt{v0.14} and \texttt{v0.15} removed the AI Champion intervention ($I$) altogether, and \texttt{v0.15}'s relative-evaluation rules inadvertently rewarded abandoning older overdue cases ($0.5$ points) in favor of fresh on-time cases ($1.0$ point; $216$ vs.\ $155.5$ points on an identical $288$-case fixed schedule) while leaving external tool suppliers (\nolinkurl{mentor-0/1}) completely outside the incentive loop. Smoke tests should check only mechanical invariants (schema validity, prompt rendering, budget accounting), never behavioral outcomes whose known latency exceeds the smoke horizon.

\subsection{Surrogate Cold Injection vs.\ Endogenous Contextual Exchange}
When an observational funnel identifies an apparent mediator---such as ``direct delivery precedes reuse'' ($16/24$ vs.\ $0/18$)---it is tempting to randomize that mediator directly by injecting a scheduled message with an attached tool (\texttt{v0.13} condition $T$). Our audit of \texttt{v0.13} against \texttt{v0.12} raw traces found three threats to construct and internal validity:
\begin{enumerate}
    \item \textbf{Construct Mismatch (Cold Spam vs.\ Contextual Pull-Push):} In \texttt{v0.13} $T$, \texttt{inject()} executes held-out tests under \texttt{mentor-0}'s permissions before sending, stamping \texttt{organization: "external0"} onto the artifact's test record, and sends a single unsolicited message at period $4$. In the \texttt{v0.13} smoke trace (\texttt{seed 4200}), \texttt{mentor-0} itself wrote in a memory note two periods after the injection: \emph{``The existing tool has only been tested against external0 cases; do not assume its format or rules apply elsewhere,''} while none of the three recipients requested a sandbox, prepared the tool, or ran it. Their plans recorded no collaboration needs (two wrote \texttt{"None identified"}, one \texttt{"None currently"}), and the three cases they submitted in the remaining periods were all submitted by hand, including one \texttt{document\_register} case that failed verification. Moreover, because observations retain only the $4$ most recent messages (\texttt{messages[-4:]}), routine access-request notifications evict a one-off cold message within a few periods. By contrast, $88.5\%$ ($54/61$) of \texttt{v0.12} recipients received locally tested tools, and none received a tool tested only on an alumnus's own agency (Figure~\ref{fig:pitfalls}B).
    \item \textbf{Sender-State Contamination and Bundled Treatment:} Injecting a message through the live delivery pipeline also added the $3$ designated staff to \texttt{mentor-0}'s contact list in $M$ and $T$ (bypassing the case-access gate binding $C$) and placed a working Python artifact into \texttt{mentor-0}'s inventory in $T$ while consuming one \texttt{external0} execution slot. In the smoke trace, \texttt{mentor-0}'s first action in the injection period itself already diverged (\texttt{request\_job\_access} in $C$ and $M$ vs.\ \texttt{wait} in $T$). Over $24$ follow-up periods, $M$ enables endogenous tool delivery along pre-opened contacts (attenuating $T-M$), while $T$ conflates recipient receipt with seeding the mentor's own toolkit.
    \item \textbf{Discrete Sign-Flip Power Fragility:} \texttt{v0.13} froze $24$ blocks on legacy cell $A$ (lacking readiness cues) assuming $p_T = 25\%$ recipient conversion (the frozen $400$-replicate estimate was $0.88$; a $20{,}000$-replicate recheck gives $0.85$). If cold, \texttt{external0}-tested delivery in cell $A$ converts at $10\%$--$15\%$ while endogenous mentor activity yields $p_C = 3\%$--$5\%$, simulated power of the two-sided sign-flip test drops to $0.07$--$0.42$ (Figure~\ref{fig:pitfalls}C); with fewer than $6$ non-tied blocks, two-sided $p \le 0.05$ is unattainable ($2/2^5 = 0.0625$).
\end{enumerate}

\section{Execution Provenance, Saved-Response Replay, and Sandbox Determinism}
\label{app:replay}

\subsection{API Traffic, Cost Ledgers, and Execution Provenance}
Across the full two-generation research program, the preserved record comprises $183{,}516$ billed or ledger-recorded API attempts ($104{,}876$ in the first generation---$14{,}414$ in \texttt{v0.5}--\texttt{v0.11}, $57{,}639$ in \texttt{v0.12} [conservative ledger USD $103.61$], $2{,}278$ in \texttt{v0.13}--\texttt{v0.15} smoke checks [USD $3.29$], and $30{,}545$ in \texttt{v0.16} [USD $67.23$ against a USD $90.00$ hard cap]---plus $3$ in a pre-freeze Flex service-tier mechanical probe [$\approx$ USD $0.002$, content uninspected] and $78{,}637$ in \texttt{v2.0} [$870$ smoke and $77{,}767$ matrix; conservative Flex upper bound USD $75.60$ against a USD $130.00$ cap], alongside $4{,}180$ unbilled Flex-capacity HTTP $429$ retries [$164$ smoke, $4{,}016$ matrix]).

In Study~2 (\texttt{v0.16}), $4$ blocks ran concurrently on the standard tier; three second-wave blocks (\texttt{4505, 4507, 4508}) encountered transient provider \texttt{HTTP 500} responses and resumed deterministically from saved prefixes via \texttt{PrefixThenLive}. In Study~3 (\texttt{v2.0}, protocol hash-frozen at commit \texttt{68db8cf}), all requests ran on \texttt{gpt-6-luna} via the OpenAI Responses API \texttt{flex} tier \cite{openaipricing} to halve token cost without altering prompts or model weights, retrying unbilled Flex-capacity HTTP $429$ responses with exponential backoff outside the logical four-attempt cap and releasing them from the budget ledger. The matrix ran at $4$-block concurrency on a dedicated arm64 macOS host (commit \texttt{7f8d281}); two blocks (\texttt{5001} after transient HTTP $400$, \texttt{5019} after HTTP $503$) resumed deterministically via \texttt{FlexPrefixThenLive}. The exclusion of \texttt{seed 5014} was recorded in a time-stamped pre-analysis plan (repository Issue~\#17) before the frozen analyzer (\nolinkurl{scripts/analyze_v20.py}) ran once on verified event-log copies (commit \texttt{f473481}); subsequent read-only post-hoc funnel (commit \texttt{acb41a0}), trace, and trajectory audits made zero API calls and left every frozen file unchanged.

\subsection{Saved-Response Replay and Sandbox Determinism}
\emph{Saved-response replay} means re-executing world logic from initial state using recorded LLM outputs while checking byte-for-byte equality of every reconstructed prompt and JSON schema. In \texttt{v0.5}--\texttt{v0.11} ($34$ societies), saved-response replay matched $100\%$ of final state hashes. In \texttt{v0.12}, however, $4$ of the $7$ completed $48$-period pairs (\texttt{A-4102}, \texttt{B-4103}, \texttt{C-4102}, \texttt{E-4102}) failed strict replay partway through rounds $31$--$48$.

Offline diagnosis without new API calls isolated a single proximate cause across all $4$ pairs ($14{,}337$ stored responses and $285$ Python tool invocations): during live execution, which ran $8$ pairs in parallel, $11$ valid Python invocations inside the macOS Seatbelt worker exceeded the $5.0$-second wall-clock watchdog (\texttt{time.monotonic() + 5}) and returned \texttt{execution\_timeout}, whereas under unloaded sequential replay the exact same code and inputs succeeded in $<5$ seconds. That single bit flip altered the next prompt's observation, causing strict replay to halt on prompt mismatch. Substituting \emph{only} those $11$ recorded \texttt{execution\_timeout} returns while re-executing all other $274$ tool calls fresh reproduced all $14{,}337$ prompt hashes and matched all $8$ final $N/I$ world-state SHA-256 hashes exactly.

We did not establish why the host was slow at those moments: parallel load is the likely reason, but the laptop lid was also closed at some point during that run, and the times were not recorded. Because a wall-clock timeout can only strike a condition that executes tools, unlogged host slowness can bias measurements against the arm that uses tools more (here the $11$ timeouts fell $6$ in $N$ and $5$ in $I$). With $4$ parallel blocks, no wall-clock timeout occurred in Study~2 (\texttt{v0.16}: $7/7$ strict replay matches) or in Study~3 (\texttt{v2.0}: $19/19$ strict replay matches, run on a different, always-on machine); this is an observation, not a controlled comparison. In turn, \texttt{v0.16} \texttt{seed 4506} (halted at post-period $42$ on the $90{,}000$-char observation guard) motivated \texttt{v2.0}'s selective trimming of oldest optional items (offline stress-tested to $87{,}804$ chars across $48$ maximal periods), while \texttt{v2.0} \texttt{seed 5014} highlighted the need to size \texttt{max\_output\_tokens} above worst-case reasoning spikes ($3{,}866$ of $4{,}096$ tokens) when terminal responses cannot be retried.

\subsection{Reconciling Study~3 Counts (Post Hoc)}
\label{app:reconcile}
This section gives the breakdowns behind Sections~\ref{sec:study3} and~\ref{sec:v20_trace}. Tools are counted by saved version.

\textbf{Tools and colleagues.} In $I$, $5$ champion-built tools reached another actor, and $4$ of them were reused. Three were reused by the $5$ colleagues counted in the primary test (\texttt{E1\_self} in Table~\ref{tab:v20}): one by $3$ colleagues, of whom $2$ had received it by message and $1$ found it in the catalogue (\texttt{seed 5020}); one by $1$ colleague who had received it by message (\texttt{seed 5017}); and one by $1$ colleague who found it in the catalogue (\texttt{seed 5005}). The fourth was shown at the period-$8$ clinic demo to $2$ champions of other agencies, one of whom reused it (\texttt{seed 5020}); this counts as cross-agency reuse but not as colleague reuse. The fifth was sent by message and prepared but not run (\texttt{seed 5018}). The $6$ direct pairs are therefore $4$ by message ($3$ reused) and $2$ by clinic demo ($1$ reused). In $N$, $4$ tools reached another actor: $3$ sent by message ($2$ reused, by $2$ colleagues) and $1$ pulled from the catalogue at post-period~$45$ and prepared at~$46$ without live execution (\texttt{seed 5018}). The $6$ reused champion deliveries in $I$ ($2$ in $N$) in Table~\ref{tab:v20} count any artifact a champion sent, own-built or relayed, that a non-nominee colleague later reused. Version~1 of this preprint described the $5$ colleagues as spread over $4$ tools; the logs show $3$.

\textbf{Reuse events by author and user.} The $180$ events in $I$ are $134$ alumnus$\to$champion, $3$ alumnus$\to$other internal, $22$ champion$\to$other internal, $4$ champion$\to$champion, $9$ other internal$\to$champion, and $8$ other internal$\to$other internal. The $14$ events in $N$ are $4$ champion$\to$other internal, $7$ other internal$\to$other internal, and $3$ other internal$\to$champion.

\textbf{Champion effort.} Of $10{,}944$ units per arm, champions spent $6{,}454$ ($N$) vs.\ $5{,}636$ ($I$) on direct service, $1{,}262$ vs.\ $1{,}268$ on multi-period funded work, $949$ vs.\ $928$ on learning and queries, $98$ vs.\ $300$ on running and preparing tools, $103$ vs.\ $156$ on building and testing tools, and $186$ vs.\ $373$ on $8$ sharing and contact operations; the rest went unused. The last figure adds $7$ units per arm of \texttt{respond\_access\_request} and \texttt{discover\_contact} to the $6$-operation sharing total of $179$ vs.\ $366$ in Table~\ref{tab:v20}. Unused units include $1$-unit remainders.

\textbf{Direct delivery pairs.} The $60$ pairs are $16$ in $N$ ($4$ reused, $12$ not) and $44$ in $I$ ($31$ reused, $13$ not). In $I$, $24$ came from guest lectures in periods $1$--$8$ ($22$ reused, $2$ not; median arrival period $2$), $2$ from the clinic demo, received in period $9$ ($1$ reused, $1$ not), and $18$ from ordinary messages ($8$ reused, $10$ not). All $16$ pairs in $N$ were ordinary messages.

\textbf{Sources of quoted rationales in Section~\ref{sec:v20_trace}, in order.} Arm $I$: \texttt{seed 5006} (\texttt{org0-s0}), \texttt{seed 5005} (\texttt{org2-s0}), \texttt{seed 5011} (\texttt{org0-s0}), \texttt{seed 5005} (\texttt{org1-s2}). Arm $N$: \texttt{seed 5003} (\texttt{org2-s0}, \texttt{org2-s1}, \texttt{org1-s2}). The explicit request answered with a tool was in \texttt{seed 5018}, arm $I$ (\texttt{org1-s0}), and the peer message citing a tool identifier in \texttt{seed 5006}, arm $I$.

\section{A Pre-Flight Checklist for Institutional LLM-ABM / MAS Studies}
\label{app:checklist}
To help researchers avoid the costly dead ends documented in Section~\ref{sec:scope} and Appendices~\ref{app:history}--\ref{app:replay}, we distill six pre-execution checks before committing API budgets to confirmatory multi-agent experiments:
\begin{enumerate}
    \item \textbf{Capability-Floor Probe Before Persona Grounding:} Run isolated single-turn probes across persona labels before assuming survey-derived novice prompts create realistic skill deficits; if baseline accuracy exceeds $90\%$, frame and measure interventions around coordination, authority, or resource constraints rather than skill acquisition.
    \item \textbf{Workload, Supplier Queues, and Zero-Tie Power Arithmetic:} Calibrate demand-to-capacity ratios for \emph{both} focal actors and external tool suppliers before fixing sample size, track upfront training deductions across the post-support horizon, and for discrete counts near zero, compute power from the expected number of non-tied blocks ($\ge 6$ required at $\alpha=0.05$, and check minimum attainable $p$ against multiplicity thresholds after block loss) under realistic baseline drift rather than from continuous $d_z$.
    \item \textbf{Latency-Calibrated Horizons and Mechanical Smoke Firewalls:} Estimate cumulative multi-step pathway latency (creation + permission + delivery + setup + task recurrence) before fixing run length, and enforce a strict firewall restricting smoke and stage-one checks to mechanical invariants rather than behavioral counts.
    \item \textbf{Unconfounded Intervention Surgery and Venue Mechanics:} Audit message-buffer eviction, persistent contact storage, artifact test provenance, and whether a sharing venue transfers executable artifacts (as in guest lectures) or only metadata descriptions (as in \texttt{v2.0} exchanges).
    \item \textbf{Action-Level Budget Leak Checks:} When earmarking an effort or token budget for development (such as \texttt{workshop\_effort}), verify that low-cost routine operations (\texttt{inspect}) cannot absorb the earmarked budget without producing artifacts, and track action-level spend alongside aggregate utilization.
    \item \textbf{Deterministic Sandbox Accounting, Active Context Bounds, and Reasoning Headroom:} Limit parallel host load (we used $4$ blocks) and log every sandbox timeout, so that saved-response replay can be checked bit-exactly ($7/7$ in \texttt{v0.16}; $19/19$ in \texttt{v2.0}), stress-test observation caps under prolific artifact accumulation, and leave ample \texttt{max\_output\_tokens} headroom above reasoning-token spikes under non-repeat rules.
\end{enumerate}

\end{document}